\documentclass[letterpaper,11pt]{article}
\pdfoutput=1 
\usepackage[utf8]{inputenc}

\usepackage[margin=1in]{geometry}
\usepackage{amsfonts}
\usepackage{amsmath}
\usepackage{amssymb}
\usepackage{amsthm}
\usepackage{graphicx}
\usepackage{float}
\usepackage{bbm}
\usepackage[font=small,labelfont=bf]{caption} 
\allowdisplaybreaks

\usepackage{bold-extra} 

\usepackage{hyperref}
\usepackage[svgnames]{xcolor}
\hypersetup{colorlinks={true},urlcolor={blue},linkcolor={DarkBlue},citecolor=[named]{DarkGreen}}

\usepackage{microtype}
\usepackage[capitalise,nameinlink,noabbrev]{cleveref}

\usepackage{xspace}

\usepackage{tikz}
\usepackage{pgfplots}
\pgfplotsset{compat=newest}
\usetikzlibrary{arrows.meta}
\usetikzlibrary{matrix,arrows,shapes,positioning,calc,snakes,decorations.markings,math}
\usetikzlibrary{arrows.meta}
\tikzset{>={Latex[width=5mm,length=5mm]}}

\pgfdeclarelayer{background}
\pgfsetlayers{background,main}

\usetikzlibrary{intersections,decorations.pathreplacing}

\usepackage{doi}

\theoremstyle{definition}
\newtheorem{definition}{Definition}

\theoremstyle{plain}
\newtheorem{theorem}{Theorem}[section]
\newtheorem{lemma}[theorem]{Lemma}

\newtheorem*{lemma*}{Lemma}
\newtheorem*{theorem*}{Theorem}
\newtheorem*{desiredlemma*}{Desired Lemma}

\theoremstyle{remark}

\Crefname{claim}{Claim}{Claims}

\DeclareMathOperator{\payoff}{payoff}
\DeclareMathOperator{\median}{median}
\DeclareMathOperator{\depth}{depth}

\newcommand{\eps}{\varepsilon}

\newcommand{\ints}{\mathbb{Z}}
\newcommand{\rationals}{\mathbb{Q}}

\title{How OpenAI Solved the $L_\infty$-Norm Contraction Problem in Polynomial Time}

\author{John Fearnley \\ \small{University of Liverpool, UK} \\
\small{\texttt{john.fearnley@liverpool.ac.uk}}}

\date{}

\begin{document}

\maketitle

\begin{abstract}
OpenAI recently published a paper showing that linear programming
can be solved in strongly polynomial time~\cite{OpenAI}. A central ingredient of that algorithm is a
polynomial time algorithm for an abstract problem that encompasses the
$L_\infty$-norm contraction problem. This manuscript gives a human-written
exposition of how OpenAI's techniques can be used to solve an $L_\infty$-contraction map.
\end{abstract}

\tableofcontents

\vfill

\small{
\paragraph{\bf AI usage statement.}
Extensive discussions with ChatGPT-6.2 Astra were used to help the author
understand the original OpenAI manuscript and to plan the exposition given here. All
text in the main body of the paper was written by the author, with AI tools
used for copy-editing and feedback on drafts only. All text in the appendix was
written by ChatGPT-6 Astra, which writes better proofs in the author's opinion.
}

\newpage

\section{Introduction}

OpenAI recently published a manuscript giving a strongly polynomial time
algorithm for the linear programming problem~\cite{OpenAI}, which resolves
Smale's 9th problem~\cite{smale}. In fact, the manuscript also gives
polynomial-time algorithms that solve a wide range of two-player game problems
including parity games, mean-payoff games, discounted games, simple-stochastic
games, and Shapley games. All of these were well-studied and important open
problems in their own right.

A central ingredient of OpenAI's result is given in Section 6 of their paper, where they
give a polynomial-time algorithm for solving an abstract problem that encompasses
the problem of finding an approximate fixed point of an $L_\infty$-contraction
map. This then resolves the computational complexity of all of the game
problems listed above, since there is a chain of reductions through each of the game
problems that ends at the $L_\infty$-contraction problem: parity games can be
reduced to mean-payoff games~\cite{Puri1995,Jurdzinski1998}, which can be reduced to discounted games
and simple-stochastic games~\cite{zwick-paterson}. Simple-stochastic games can
be reduced to approximating the value of a Shapley game~\cite{Condon1992,EtessamiYannakakis2010}, and the
Shapley game problem itself can be formulated as a monotone contraction in the
$L_\infty$-norm~\cite{Shapley1953,EPRY2020,monotone-contraction}.

The purpose of this manuscript is to give a human-written exposition of how
OpenAI's techniques can be used to find an approximate fixed point of an
$L_\infty$-contraction map. In Section~\ref{sec:hvp} we introduce an abstract
problem that we call the $L_\infty$-norm hidden vector problem. This gives a
discrete formulation of the properties that one obtains when solving an
$L_\infty$-contraction map. Then in Section~\ref{sec:algorithm} we give an
extensive human-written account of how OpenAI's techniques can be used to solve
the $L_\infty$-norm hidden vector problem in polynomial time, with four
AI-written technical lemmas in the appendix being used to give the formal proof
of correctness. Finally, in Section~\ref{sec:contraction} we show that the
problem of finding an approximate fixed point of an $L_\infty$-contraction map
can be reduced to the $L_\infty$-norm hidden vector problem, thereby giving a
polynomial-time algorithm for $L_\infty$-contraction maps and all of the game
problems that we mentioned above. 

It should be noted that we have deviated somewhat from the material in the
OpenAI manuscript. They do not use the exact definition of the
$L_\infty$-norm hidden vector problem that we use here. We formulate that
problem to show how OpenAI's techniques can be applied directly to a problem
derived from an $L_\infty$-contraction map. 
Also, this captures only one of the steps that OpenAI use to provide a
strongly polynomial-time algorithm for linear programming. It takes considerably
more effort beyond what we describe here to obtain that result.

\section{The $L_\infty$-norm hidden vector problem}
\label{sec:hvp}

\paragraph{\bf The problem.}

For every natural number $n$, we use $[n] = \{1, 2, \dots, n\}$ to denote the
set of natural numbers less than or equal to $n$. 
For given natural numbers $n$ and $d$, we use $G_{n, d} = [n]^d$ to denote the
$d$-dimensional grid defined over $[n]$. 

In the hidden vector problem, we know that there exists some hidden vector $h
\in G_{n, d}$, and moreover we know that each coordinate of $h$ is even. Our
task is to find $h$. We are given access to an
\emph{$L_\infty$-norm oracle} $f : G_{n, d} \to \{-,+\}^d$ for $h$, which is defined
as follows. For every $x \in G_{n, d}$ we have the following.
\begin{itemize}
\item If $| x_i - h_i | = \| x - h \|_\infty$ then $f_i(x) = +$ whenever $x_i \le
h_i$ and $f_i(x) = -$ whenever $x_i > h_i$. 
\item If $| x_i - h_i | < \| x - h \|_\infty$ then $f_i(x)$ can be arbitrary.
\end{itemize}
In other words, $f(x)$ tells us the direction to move in each dimension that
achieves the $L_\infty$-norm $\| x - h \|_\infty$ between $x$ and $h$, but gives us no
useful information for any other dimensions.

Why does it matter that every coordinate of $h$ is even? The problem actually
straightforwardly requires exponentially many queries if that promise is not
made: we can build an instance over $\{1, 2\}^d$ such that $f_i(x) = +$
whenever $x_i = 1$ and $f_i(x) = -$ whenever $x_i = 2$, with the exception that
for $h$ itself we define $f_i(h) = +$ for all $i$. It is not difficult to
verify that $f$ is an $L_\infty$-norm oracle for $h$, and also that each query to $f$
at a point $x$ other than $h$ reveals no information other than $x \ne h$. So
an algorithm would be forced to exhaustively try all possible candidates on
this instance.

However, if we could query the point $(1.5, 1.5, \dots, 1.5)$ in this instance,
then an $L_\infty$-norm oracle would be forced to reveal the exact location of $h$.
Forcing $h$ to have even coordinates effectively gives us this power in the
problem that we have defined.

\paragraph{\bf The connection with $L_\infty$ contraction.}

In an $L_\infty$-contraction map we are given a function $f : [0, 1]^d \to [0,
1]^d$ and a contraction factor $\lambda \in [0, 1)$ with the promise that 
\begin{equation*}
\| f(x) - f(y) \|_\infty \le \lambda \cdot \| x - y \|_\infty.
\end{equation*}
Every contraction map has a unique fixed point $x^*$ satisfying $x^* = f(x^*)$
by Banach's theorem~\cite{Banach}.  

To see the connection with the discrete problem that we have just defined,
consider querying a point $x \in [0, 1]^d$, and let $i$ be a dimension such
that $| x_i - x^*_i | = \| x - x^*\|_\infty$. We must have $\| f(x) - x^*
\|_\infty
\le \lambda \cdot \| x - x^*\|_\infty$ because $x^*$ is a fixed point. This in
turn implies that $| f(x)_i - x^*_i| \le \lambda \cdot | x_i - x^*_i|$, and
this means that $f(x)_i - x_i$ has to tell us the correct direction to move in
dimension $i$ to reach $x^*$ from $x$. This is not necessarily the case for any
dimension $i$ with $| x_i - x^*_i | < \| x - x^*\|_\infty$. For these
dimensions, the direction given by $f$ could move us further away from $x^*$ in
dimension $i$. 

These are exactly the properties that we have encoded in an $L_\infty$-norm
oracle. So the $L_\infty$-norm hidden vector problem corresponds to an abstract
problem in which we have access to a function that gives directions akin to
those that are returned by an $L_\infty$ contraction.
We will formally reduce the $L_\infty$ contraction problem to the $L_\infty$ hidden
vector problem in Section~\ref{sec:contraction}.

\section{A polynomial-time algorithm for the $L_\infty$-norm hidden vector problem}
\label{sec:algorithm}

In this section we give a polynomial-time algorithm for the $L_\infty$-norm hidden
vector problem. Throughout this section we fix an instance of the problem
defined in a grid $G = G_{n, d}$ by the $L_\infty$-norm oracle $f$ for the hidden vector $h$. 

\subsection{Bets and bettors}

A \emph{bet} is a tuple $b = (i, a, \sigma)$ where $i$ is a dimension, $a$ is an
even number in $[n]$, and $\sigma$ is in the set $\{+, -\}$.
The bet $(i, a, \sigma)$ represents a proposition about the value of $h$ in
dimension $i$. 
\begin{itemize}
\item If $\sigma = +$, then the bet states that $h_i \ge a$.
\item If $\sigma = -$, then the bet states that $h_i \le a$. 
\end{itemize}
We say that a bet is \emph{correct} if it actually knows some coordinate of
$h$. That is, $(i, a, \sigma)$ is correct if $a = h_i$. 

A \emph{bettor} $B$ has an ordered sequence of exactly four bets, meaning that
a bettor can hold the same bet more than once. We should intuitively think of
the bets belonging to each bettor as their beliefs about $h$. We say that a
bettor is correct if all of their bets are correct.

The OpenAI manuscript refers to bettors as experts, using terminology from
multiplicative weights update (MWU) methods. Indeed, as we will see, the wealth of
each bettor will be updated by a multiplicative rule. However, there will be
significant deviations from MWU-type approaches, and we find the bet and bettor
analogies to be more helpful in understanding the approach.  

Each bettor has a \emph{betting threshold} $\tau_B$ and an
\emph{threshold update rule} that is either ``default'', or a tuple $(j, b_t)$,
where $b_t$ is a bet, and $j$ is an integer satisfying $0 \le j < D$, where
$D$ is the recursion depth limit of the algorithm. Bettors $B$ with default
betting rules have their betting threshold set so that $\tau_B = 1$ throughout
the algorithm. Bettors $B$ with tuple-valued thresholds will initially have
their threshold set so that $\tau_B = n$, and this threshold will cause them to
never bet. This threshold will be updated during the algorithm, as we will
describe later.

The algorithm will consist of a series of betting rounds. In each round, the
algorithm proposes some point $x \in G$, and each bettor $B$ selects a
(possibly empty) set $P(B) \subseteq B$ of their bets to \emph{play}. The
bettors are gambling over the values returned by $f(x)$. To compute the \emph{payoff} of a
bet $b$, we first compute the \emph{feedback vector} $v = f(x)$, and then
define 
\begin{equation*}
\payoff(b, v) = \begin{cases}
\phantom{-}1 & \text{if $v_i = \sigma$,} \\
-1 & \text{otherwise.}
\end{cases}
\end{equation*}
That is, a bettor placing a bet $(i, a, \sigma)$ is rewarded for betting
correctly on the direction returned by $f_i(x)$.
Some rounds will use different feedback vectors, which will be discussed later. 

Bettors place their bets according to a fixed set of rules. 
At a proposed point $x$, the score of a bet $b=(i,a,\sigma)$ is
\begin{equation*}
s_b(x) = \begin{cases}
a - x_i & \text{if $\sigma = +$,} \\
x_i - a & \text{if $\sigma = -$.}
\end{cases}
\end{equation*}
Intuitively, if the bettor believes that $h_i \ge a$, then they give positive
score to $x$ whenever $x_i < a$, and negative score when $x_i > a$. The bettor
$B$ selects the set $P(B)$ of bets to play by comparing their scores to their
betting threshold $\tau_B$ in the following way. 
\begin{enumerate}
\item Compute the maximum score $M_B(x) = \max_{b \in B} s_b(x)$. 
\item If $M_B(x) \ge \tau_B$ then play $\{ b \in B \; : \; s_b(x) = M_B(x)\}$, which is the set of bets that achieve the maximum score.
\item If $M_B(x) < \tau_B$, then do not play any bets.
\end{enumerate}
This intuitively lines up with the fact that $f$ is an $L_\infty$-norm oracle: we can
only hope to predict the output of $f$ on the dimensions that achieve the
maximum in $\| x - h \|_\infty$, so it makes sense to play only the bets that
achieve the maximum score. Of course, that maximum may occur only in some
dimension $i$ for which the bettor holds no bet, in which case, the bettor may
still lose. 

Also note that setting $\tau_B = n$, as we have done initially for all bettors
with non-default threshold rules, will indeed cause that bettor to never bet,
since the maximum possible score for any point $x$ is $n - 1$.

We define the payoff of a bettor $B$ on feedback vector $v$ as follows. Let $M
= M_B(x)$, and let $L
= \min_{b \in P(B)} \payoff(b, v)$ in the case where $P(B)$ is non-empty, and
let $L = 0$ when $P(B)$ is empty.
\begin{equation*}
\payoff(B, x, v) = \begin{cases}
L & \text{if $M > \tau_B$,} \\
\min(L, 0) & \text{if $M = \tau_B$,} \\
0 & \text{if $M < \tau_B$.}
\end{cases}
\end{equation*}
In other words, if $M > \tau_B$, then the bettor plays their bets and wins only if
\emph{all} of their bets win. If $M < \tau_B$, then the bettor plays nothing and
receives zero payoff. The tied case where $M = \tau_B$ gives the bettor the worst
of both worlds: they still place their bets and they lose if any of those bets lose,
but they win nothing in the case where all of the bets win.

The algorithm will maintain a set $\mathcal{B}$ consisting of every possible
bettor for the grid $G$, which also includes every possible threshold rule.
There are $q=2 \cdot d \cdot \lfloor n/2\rfloor$ possible bets and hence
$q^4$ sequences of four bets. There are $1 + D \cdot q$ distinct
threshold rules, where the $1$ counts the default rule, and the $D \cdot q$
corresponds to the fact that a non-default threshold rule is a tuple $(j, b_t)$ where
$b_t$ is a bet and $j$ is a
non-negative integer strictly less than $D$.  So the
total size of $\mathcal{B}$ will be bounded by  $q^4 \cdot (1 + D
\cdot q)$.

The value $n$ will be presented in binary and $D$ will be chosen to be $O(\log
d)$, so this set can be exponentially large in the input length even for fixed
$d$. This will not be a problem, because we can show that $\mathcal{B}$ can be
represented in a succinct way, but for the sake of exposition we will first
present the algorithm without commenting on the representation of
$\mathcal{B}$, and then later return in Section~\ref{sec:bettors} to argue that
this issue can be dealt with.

\subsection{Choosing a proposed point}

In each round of the algorithm, each bettor $B \in \mathcal{B}$ has some
current strictly positive wealth $w_B \in \rationals$. The algorithm selects a
\emph{balanced} point $x \in G$, which is a point such that, for every feedback
vector $v \in \{-,+\}^d$ we have
\begin{equation*}
\sum_{B \in \mathcal{B}} w_B \cdot \payoff(B, x, v) \le 0.
\end{equation*}
In other words, if every bettor staked their entire wealth on their bets, then
no matter what feedback we receive at $x$, the total wealth of the bettors will
not increase. 

This is similar in spirit to the balanced points used by the query-efficient
algorithm for $L_\infty$-contractions~\cite{ChenLiYannakakis2025}. However,
that algorithm tries to balance the amount of space that is ruled out by the
next query, while this algorithm balances the payoffs of the bettors. 

The algorithm needs to find a balanced point in each round. To do so, it will
find a point $x \in G$ that minimizes the following function $\Phi$. 
\begin{align*}
U_B(x) &= \max(0, M_B(x) - \tau_B), & \Phi(x) &= \sum_{B \in \mathcal{B}} w_B \cdot U_B(x). 
\end{align*}
Here $M_B(x)$ is the maximum score for the bettor $B$ that we defined earlier.
Thus, $U_B(x)$ gives us the amount by which bettor $B$'s maximum score exceeds
their betting threshold $\tau_B$, and we cap this from below at $0$ in the case
where no bet of $B$ exceeds the threshold. The function $\Phi$ then takes a
wealth-weighted sum over the $U_B$ values for each bettor. 

Clearly finding a minimizer of $\Phi$ will take exponential time if
$\mathcal{B}$ is represented explicitly. We will deal with that later and
proceed for now assuming that a minimizer of $\Phi$ can be computed in
polynomial time.

We now show that minimizing $\Phi$ yields a balanced point. The high-level
intuition for this is as follows. Suppose that the bettors can collectively make
money at some point $x$. If this is the case, then we can find at least one
dimension $i$ in which the money made for betting that the feedback vector will
return $+$, say, for $x$ exceeds the money lost for betting that the vector
will return $-$ at $x$. Moving $x$ in any such dimension
should help to decrease $\Phi$: shifting $x$ upward will decrease the score of the bets for
$+$ while increasing the score of bets for $-$. Since the money bet on $+$
exceeds the money bet on $-$, the wealth-weighted sum of the scores for that
dimension should
decrease when we do this. Of course, the set of bets that a bettor plays is itself defined by the
maximum score for that bettor, and moving $x$ can change that maximum, so the full argument
must carefully choose a direction at $x$ to decrease $\Phi$. 

The proof of the following lemma is given in Appendix~\ref{app:balanced}.

\begin{lemma}
\label{lem:balanced}
Any point $x \in G$ that minimizes $\Phi(x)$ is a balanced point.
\end{lemma}

In each round, each bettor will wager $1/16$ of their
current wealth. If bettor $B$ starts the round with
wealth $w_B$ then their wealth at the end of the round will be 
\begin{equation*}
w'_B = w_B \cdot (1 + (1/16) \cdot \payoff(B, x, v)). 
\end{equation*}
So their wealth is multiplied by $17/16$ when their payoff is $1$, and
their wealth is multiplied by $15/16$ when their payoff is $-1$. 
Their wealth remains unchanged when their payoff is $0$. 

Since the algorithm will choose $x$ to be a balanced point, we get as an
immediate consequence that
\begin{align*}
\sum_{B \in \mathcal{B}} w'_B &= 
\sum_{B \in \mathcal{B}} w_B  + \frac{1}{16} \cdot \sum_{B \in \mathcal{B}} w_B \cdot
\payoff(B, x, v) \\
&\le \sum_{B \in \mathcal{B}} w_B.
\end{align*}
So the total amount of wealth cannot increase in any round of the algorithm.

\subsection{The algorithm}

The overall goal of the algorithm is to find a point $x \in G$ such that $\|x -
h \|_\infty \le 1$, at which point we can immediately recover $h$. 

\begin{lemma}
\label{lem:finish}
If $x \in G$ is a point satisfying $\|x - h \|_\infty \le 1$, then we can make
a single query and recover $h$. 
\end{lemma}
\begin{proof}
Recall that all coordinates of $h$ are required to be even. Since $\|x - h
\|_\infty \le 1$, this implies that $x_i = h_i$ for every dimension $i$ in
which $x_i$ is even. Moreover, for every dimension $i$ in which $x_i$ is
odd, we have $|x_i - h_i| = 1 = \|x - h \|_\infty$. Thus $f(x)$ is required to
orient all such dimensions $i$ toward $h$, and so we can recover $h$ by
querying $f(x)$. 
\end{proof}

\paragraph{\bf A thought experiment.}

Let us temporarily ignore the requirement that all bettors have exactly four
bets, and imagine that we had an omniscient bettor who has a default threshold
and the set of bets 
\begin{equation*}
\{ (i, h_i, +), (i, h_i, -) \; : \; 1 \le i \le d\},
\end{equation*}
or in other words, the bettor knows exactly where $h$ is in all dimensions and
bets accordingly.

Note that such a bettor will win at every point $x$ for which $\| x - h
\|_\infty > 1$. They know exactly which dimensions $i$ achieve the maximum in
$\| x - h \|_\infty$, and whenever $\| x - h \|_\infty > 1$, their score
functions will exceed their betting threshold and cause them to bet correctly
on exactly those dimensions. Since $f$ is an $L_\infty$-oracle, it will return a
feedback vector pointing toward $h$ in those dimensions, and the bettor will
multiply their wealth by $17/16$. 

If such a bettor existed in our system, then the algorithm would be able to terminate
quickly. Since the algorithm only ever proposes a balanced point, the overall
wealth of the market cannot increase, but our omniscient bettor increases their
wealth exponentially in the number of rounds
in which the proposed point $x$ satisfies $\|x - h\|_\infty > 1$.
So after a logarithmic number of
such rounds, the algorithm would have to query points $x$ satisfying $\| x - h
\|_\infty \le 1$ to prevent our bettor from winning more than all of the wealth in
the system. After double that number of rounds, the median point queried would
satisfy $\| x - h \|_\infty \le 1$, so the median $m$ of the queried points
would satisfy $\| m - h \|_\infty \le 1$, and the algorithm could then use
Lemma~\ref{lem:finish} to recover $h$.

Of course, we have no such bettor in our system. Each of our bettors has only
four bets. Even if those bets correctly identify $h$, they may do so in
dimensions that do not achieve the maximum in $\| x - h \|_\infty$, which can
cause them to lose, and have their wealth down-weighted. In the case where only
a single dimension $i$ achieves the maximum in $\| x - h \|_\infty$, the amount
lost by the bettors who know $h$ in dimensions other than $i$ will outweigh the
amount won by the bettors who know $h$ in dimension $i$. So simply querying
balanced points is not enough to concentrate the wealth among the bettors that
know $h$.

\paragraph{\bf Finding an extra point.}

Our goal then is to increase the chance that a bettor that knows $h$ wins. 
Suppose that we have chosen a balanced point $x$ with $\| x - h \|_\infty > t$
for some integer $t$. Suppose further that we are given a point $y$ with the
promise that $\| y - h \|_\infty \le t$. Make a single query $v = f(y)$, and
define the \emph{modified feedback} $v'$ so that
\begin{equation*}
v'_i = \begin{cases}
+ & \text{if $y_i > x_i$,} \\
- & \text{if $y_i < x_i$,} \\
v_i & \text{if $y_i = x_i$.}
\end{cases}
\end{equation*}
In other words, move from $x$ towards $y$ in each coordinate for which $y$
disagrees with $x$, and follow the $L_\infty$-oracle at $y$ for each other coordinate.

We say that a feedback vector $v$ is \emph{correct} for some dimension $i$ at a
point $x$ if $v_i = +$ whenever $x_i \le h_i$, and $v_i = -$ whenever $x_i >
h_i$. 
\begin{lemma}
\label{lem:y}
If $t \ge 1$ and $\| y - h \|_\infty \le t$, then $v'$ is correct at $x$ for
every dimension $i$ in which $|x_i - h_i| \ge t$.
\end{lemma}
\begin{proof}
If $|x_i - h_i| > t$ then $y_i$ must be closer to $h_i$ than $x_i$ because
$|y_i - h_i| \le t$, so moving towards $y_i$ is correct. If $ |x_i - h_i| = t$,
then either $|y_i - h_i| < t$, in which case the previous argument applies, or
$|y_i - h_i| = t$ meaning that $i$ is a dimension that achieves the maximum in
$\| y - h \|_\infty$, so $f_i(y)$ is required to give us a correct
direction at $y$. If $x_i = y_i$ then this feedback is also correct at
$x$, while if $x_i \ne y_i$, then the two points lie on opposite sides of $h$
in dimension $i$, so moving towards $y_i$ is correct.
\end{proof}

The idea is that having the extra point $y$ and using the modified feedback
vector at $x$ gives more winning dimensions for the bettors. The function $f$
may only give correct feedback in a single dimension, but the modified feedback
vector for a suitably good point $y$ can give correct feedback in many more
dimensions.

Indeed, suppose that a bettor has guessed correctly for all four of their bets,
and that $t > \tau_B$, where $\tau_B$ is that bettor's threshold. If at least
one of that bettor's bets has score at least $t$, then they must win when we
use the modified feedback vector: the scoring function ensures that the bettor
only plays bets with score at least $t$, and the previous lemma guarantees that
the bettor receives correct feedback on any such bet.

\paragraph{\bf A recursive algorithm.}

Where does the point $y$ come from? We obtain it by calling ourselves
recursively. The idea of obtaining more reliable feedback via recursion has
already been used in prior work that gave quasi-polynomial-time algorithms for
$L_\infty$-contraction maps~\cite{SoleymaniFarina2026}, though here the exact
mechanisms differ.

Each round of the algorithm uses the following procedure.

\begin{enumerate}
\item First select a balanced point $x$ according to the current wealth of the
bettors, and fix the bets for each of the bettors.

\item Set $c = 1/(2^{14})$. Split each bettor's wealth into a fraction $(1 - c) \cdot w_B$ that will
be kept by the parent, and a fraction $c \cdot w_B$ that will be sent to the
recursive call.

\item Make a recursive call. The recursive call receives 
the $c \cdot w_B$ fraction of the wealth for each bettor, and a history
containing the balanced points $x$ that have been fixed so far in the recursive
call stack. We also adjust the thresholds of each of the bettors in the child
call in the following way.
\begin{itemize}
\item If the current recursive call is at depth $j$, where we consider the main
call to have depth $0$, then each bettor $B$ with the threshold rule $(j, b_t)$
has their threshold updated to $\tau_B = \max(1, s_{b_t}(x))$ in the child
call.
\item All other bettors do not change their betting threshold.
\end{itemize}
This causes a bettor with the rule $(j, b_t)$ to become live, since previously
they had $\tau_B = n$ and did not bet. Their new threshold refers to the score
of the bet $b_t$ at the proposed point $x$ in the current recursive call. We
will not be able to understand why this is a good idea until we have discussed
further how the proof works.

\item The recursive call returns the point $y \in G$ and updated wealth values
$r_B$ for each of the bettors, with the property that $\sum_{B \in \mathcal{B}}
r_B \le c \cdot \sum_{B \in \mathcal{B}} w_B$, meaning that each recursive call
does not increase the wealth that was sent to it.

\item Resolve the bets for $x$ using the modified feedback vector $v'$ computed
from $y$. Each bettor receives the updated wealth 
\begin{equation*}
(1-c) \cdot w_B \cdot (1 + (1/16) \cdot \payoff(B, x, v')) + r_B,
\end{equation*}
so the wealth that was retained is updated via the usual rule, and the wealth
returned from the recursive call is then added to that total. 
\end{enumerate}
There is no guarantee at all here that the point $y$ satisfies the precondition
of Lemma~\ref{lem:y} for some useful value of $t$. The overall thrust of the
argument is that if the point $y$ does satisfy the precondition of
Lemma~\ref{lem:y}, then enough correct bettors will win, and wealth will be
further concentrated among them. If $y$ does not satisfy that precondition,
then the returned wealth values $r_B$ will be enough to offset the amount lost
in aggregate by the correct bettors in the main algorithm.

Each inner recursive call of the algorithm runs for a fixed number of rounds $r
= 2^{19} + 1$. The outermost call to the algorithm runs
instead for a polynomial number of rounds $r_0$, which will be
fixed later.
The depth of the recursion is fixed to a limit of $D$, where $D$ is
the smallest odd integer greater than $\log_{5/4}(2d)$. 
These facts immediately tell us that the algorithm runs in polynomial time, so
long as we continue to ignore the representation of the set of bettors
$\mathcal{B}$: each recursive call can be represented as a tree with
constant branching factor $r$ and logarithmic depth $D$, giving us a
polynomially sized tree, and the outermost algorithm considers polynomially many
such trees.

When the algorithm terminates it must return a point and updated wealth values
for each of the bettors. For the latter, the algorithm simply returns the final
wealth values at the end of the final betting round. For the former, the algorithm uses
the following procedure.
\begin{itemize}
\item The algorithm generates a sequence of points $y^1$, $y^2$, $\dots$,
$y^k$, consisting of the points returned by each of its recursive calls, where
$k = r$ for the inner recursive calls, and $k = r_0$ for the outermost call.
It returns the point $m \in G$, which is the coordinate-wise median of the $y^i$
points, meaning that $m_i = \median(y^1_i, y^2_i, \dots, y^k_i)$ for all $i$. 

\item At the base case of the recursion, when the depth limit $D$ has been
reached, the algorithm does not run any rounds. It instead inspects the
sequence of proposed points $x^1$, $x^2$, $\dots$, $x^D$ made in the recursive
call stack, and returns the coordinate-wise median of those points.
The base case returns the same wealth values that it received back to its
caller.
\end{itemize}
At this stage, it should not be fully obvious why these choices are correct. To
understand why the median is the correct thing to do, we must first discuss how
the proof of correctness works.
That proof will ultimately show that the outermost recursive call always returns a
point $y$ satisfying $\| y - h \|_\infty \le 1$, and then
Lemma~\ref{lem:finish} can be applied to that point to recover $h$ with one
further query.

\subsection{The proof}

\paragraph{\bf The quantities tracked by the proof.}

The proof assigns each recursive call of the algorithm two values.
\begin{itemize}
\item A target value $t$, with the idea being that the goal of the recursive
call is to find a point $y$ satisfying $\| y - h \|_\infty \le t$. A recursive
call is not under a strict obligation to satisfy that goal: we say that the
call \emph{succeeds} if the point $y$ satisfies $\| y - h \|_\infty \le t$ for
that call's assigned value of $t$, and that it \emph{fails} otherwise.
The target value for the outermost call is $1$, because that call is looking for
a point $y$ satisfying $\| y - h \|_\infty \le 1$.

\item A probability distribution $p$ over the set of \emph{signed coordinates}
$U = \{ (i, \sigma) \; : \; 1 \le i \le d \text{ and } \sigma \in \{-, +\}\}$. 
The proof sets the distribution to be uniform for the outermost call.
This distribution will keep track of which signed coordinates have correct bets
that have repeatedly received high scores during a branch of the recursion.
\end{itemize}
It should be emphasized that these are proof-only values. Each call of the
algorithm has no idea what value $t$ or distribution $p$ the proof will
eventually assign to it. It simply mechanically carries out the steps that we
have specified above.

Each call receives its values for $t$ and $p$ in the proof, and keeps them
throughout all of its rounds. However, the proof can modify $t$ and $p$ when it
assigns new values to each of the recursive calls that are made. 
This is done in the following way. Suppose that the current round has proposed
the point $x$. 

\begin{enumerate}
\item For each signed coordinate $u = (i, \sigma)$, let $b_u = (i, h_i,
\sigma)$ be the correct bet for that coordinate, and let $s_u = s_{b_u}(x)$ be
the score of the bet $b_u$ at $x$. Construct an ordering $u_1, u_2, \dots,
u_{2d}$ over the signed coordinates in which the scores weakly decrease,
meaning that $s_{u_i} \ge s_{u_{i+1}}$ for $1 \le i < 2d$. Ties in this ordering can
be resolved arbitrarily.

\item Now we fix the child's target value $t'$. Compute $H = \sum_{u \in U :
s_u > t} p(u)$ to be the probability mass assigned to coordinates whose scores
exceed the parent's target $t$.
\begin{itemize}
\item If $H \le 1/5$ we call the current round a \emph{light} round. The
target of the child call $t'$ will be the same as the parent's target $t$. 

\item If $H > 1/5$ the current round is a \emph{heavy} round. 
Here we say that
a coordinate $u$ is a
\emph{pivot} if both of the following hold.
\begin{align*}
\sum_{w \in U : s_{w} > s_{u}} p(w) &< 1/5 & 
\sum_{w \in U : s_w \ge s_u} p(w) \ge 3/16.
\end{align*}
In other words, the mass assigned by $p$ to all signed coordinates with scores
strictly better than $u$ is strictly less than $1/5 = 0.2$, 
and when we include the mass of all signed coordinates with scores equal to
$u$, the sum is at least $3/16 = 0.1875$. 
Since $p$ is a probability distribution, and since $3/16 < 1/5$, there always
exists at least one pivot, and there may be multiple pivots. The proof
selects a pivot $u$ and sets the child's target $t' = s_u$. The exact pivot
chosen here will be fixed later in the proof.
\end{itemize}

\item Finally we choose a distribution $p'$ for the child call. 
The idea is to boost the probabilities assigned to the highest-scoring $1/5$
of the mass in $p$ by a factor of four. We can do this mechanically in the
following way. 
\begin{itemize}
\item Initialize $b = 1/5$. 
\item Visit each signed coordinate $u_i$ in order starting from $i = 1$. Set
$a_i = \min(p(u_i), b)$ and $b = b - a_i$. The $a_i$ variables identify the $1/5$
of the probability that is to receive the boost. 
\item Set 
\begin{equation*}
p'(u_i) = \frac{p(u_i) + 3 \cdot a_i}{8/5}.
\end{equation*}
The $3 \cdot a_i$ term gives the boost to the selected coordinates, while the
denominator is $1 + 3/5$, which renormalizes the entire distribution to account
for the boosted probabilities that we have injected. 
\end{itemize}
\end{enumerate}

These choices ensure two important properties. In every round we have 
\begin{equation}
\label{eqn:boost}
\sum_{u \in U : s_u > t'} p(u) \le 1/5,
\end{equation}
meaning that the probability that the parent assigns to signed coordinates
whose score exceeds the child's target $t'$ for the currently proposed point
$x$ is at most $1/5$. In a light round this is immediate, while in a heavy
round we select the pivot element to ensure that this is the case. 

Secondly, in each heavy round we have $t' > t$ because $H > 1/5$, which means
that the inequalities defining a pivot ensure that $s_u > t$ for any pivot $u$. 
Moreover, we have 
\begin{equation*}
\sum_{u \in U : s_u \ge t'} p(u) \ge 3/16,
\end{equation*}
so the parent assigns probability mass at least $3/16$ to signed coordinates
with score greater than or equal to the new target $t'$.

\paragraph{\bf Why four bets is enough.}

We are now in a position to describe the reason why each of our bettors holds
exactly four bets. Suppose that we are in a heavy round, and that our child
call succeeds and gives us the point $y$ with $\|y - h \|_\infty \le t'$. 
Suppose further that we draw a signed coordinate $(i, \sigma)$ according to the
probability distribution $p$, and consider the correct bet $b = (i, h_i, \sigma)$. 
The inequality that we have just presented implies that the probability that $b$'s
score meets or exceeds~$t'$ is at least $3/16$. 

Lemma~\ref{lem:y} states that, since the recursive call succeeded, any correct
bet with score greater than or equal to $t'$ will win. So if a bettor $B$ only has
correct bets, and at least one of those bets has score greater than or equal to
$t'$, and also their threshold satisfies $\tau_B < t'$,
then we have both of the following.
\begin{itemize}
\item They will play at least one bet, since their score exceeds the threshold.
\item They always win their bet, because they bet correctly on bets that have
score at least $t'$. 
\end{itemize}

The fact that $p$ is concentrated allows us to argue that enough correct
bettors will win. Suppose we draw four correct bets with replacement from the
distribution $p$. Each of these bets individually has at least a $3/16$ chance
of having score greater than or equal to $t'$. So the probability that at least
one bet has this property is at least
\begin{equation*}
1 - (1 - 3/16)^4 > 0.56.
\end{equation*}
Four is the smallest number for which this lower bound exceeds $1/2$. 

So consider the payoff of a correct bettor. Their payoff is $1$ when they win
and at least $-1$ when they lose. If $q$ denotes the probability that any
individual bet has score at least $t'$, then their expected payoff is at least
\begin{align*}
& \Bigl(1 - (1 - q)^4\Bigr) - (1 - q)^4 \\
&= 1 - 2 \cdot (1 - q)^4 \\
&\ge 1 - 2 \cdot (1 - 3/16)^4 \\
&> 1/8.
\end{align*}
This means that in every successful heavy call, the expected payoff of a
correct bettor drawn according to $p$ with $\tau_B < t'$ is positive. This
replicates the idea that we were aiming for in our omniscient bettor thought
experiment.

\paragraph{\bf Light rounds and the median return value.}

Recall that in every light round, the recursive call receives the same target
$t$ as the parent. Recall also that a call succeeds if it returns a point $y$
satisfying $\| y - h \|_\infty \le t$. 

The following lemma shows that the algorithm will succeed if more than half of
its recursive calls are light rounds that succeed. In brief, this is because
the majority of the points $y$ returned satisfy $\| y - h \|_\infty \le t$, and
so the median of those values satisfies that inequality too. This explains why
the algorithm uses the median to determine its return value.

\begin{lemma}
\label{lem:median}
If more than half of the rounds of the algorithm are light and have successful
recursive calls, then the algorithm succeeds.
\end{lemma}
\begin{proof}
Let $y^1$, $y^2$, $\dots$, $y^k$ be the sequence of points returned by the
recursive calls made by the algorithm. Since more than half of the recursive
calls were successful for the target $t$, we have that
more than half of the points $y^i$ satisfy $y^i_j \in [h_j - t, h_j + t]$ for
each dimension $j$.
Therefore the median of those values also lies within $[h_j - t, h_j + t]$ for
each dimension $j$,
meaning that the point returned by the algorithm satisfies $\| y - h \|_\infty
\le t$, and the algorithm itself is successful. 
\end{proof}

The contrapositive of this lemma tells us the circumstances under which the
algorithm might not succeed: if the algorithm does not succeed, then in at
least half of the rounds we either have an unsuccessful recursive call, or a
heavy round with a successful recursive call. Heavy rounds with successful
recursive calls can be dealt with via the four-bet argument that we have
already laid out, which leaves the unsuccessful recursive calls as the
remaining problem.

Another important property of successful light rounds is that no correct bettor
with threshold $\tau_B = t$ can lose money. If the maximum score of their bets
is strictly less than $t$, then they do not play any bets and therefore cannot
lose. On the other hand, if their maximum score is at least $t$, then
because the round is successful, Lemma~\ref{lem:y} implies that they receive
correct feedback on any bet that they do play, which means that they also cannot
lose money in this case.

\paragraph{\bf Base-case calls always succeed.}

Unsuccessful recursive calls are the remaining problem that we need to deal
with, and the first thing to note is that no base-case call can be
unsuccessful.

The following lemma proves this. The high-level idea is that if the median
computed by the base-case call fails at the target $t$ assigned to that call,
then it also fails to hit the target for every ancestor with its own target
$t'$, because targets only increase as we descend down the recursive call tree,
so $t' \le t$. Because the call returns a median, we can pick a particular
signed direction $u$ that must fail in this way in more than half of the
ancestors. We then use that to argue that each of those ancestors must have
boosted $u$ when they assigned a probability vector to their child, and
conclude that $u$ must have been boosted more than $D/2$ times before we
reached the base case. But this then gives us our contradiction, because
boosting a probability that many times would cause it to rise strictly
above~$1$.

\begin{lemma}
\label{lem:base-case}
Every base-case recursive call succeeds.
\end{lemma}
\begin{proof}
Suppose for the sake of contradiction that a base-case call with target $t$ and
distribution $p$ fails. Let $x^1$ through $x^D$ be the values received by the
call from the recursive call stack, and let $m$ be the median computed from
these values. Since the call fails, we have $m_i
\not\in [h_i - t, h_i + t]$ for some dimension $i$. In particular, we define
the signed direction $u = (i, \sigma)$ to capture this failure: $\sigma = +$ if
$m_i < h_i - t$ and $\sigma = -$ if $m_i > h_i + t$. Since $m_i$ is a median,
this implies that more than half the values $x^j_i$ fail to lie inside $[h_i -
t, h_i + t]$ with the same direction $u$. 

Recall that target values $t$ only increase as we descend through recursive
calls. So consider an ancestor with probability distribution $p'$ that made a
recursive call with target $t'$, and observe that $t' \le t$. If that ancestor
proposed a point $x^j$ for which $x^j_i$ fails with direction $u$
for the range $[h_i - t, h_i + t]$,
then $x^j_i$ also lies strictly outside the ancestor's recursive call range
$[h_i - t', h_i + t']$ with the same direction $u$.

Equation~\eqref{eqn:boost} states that the amount of mass assigned to all
direction vectors that fail with target $t'$ is at most $1/5$. The probability
vector given by the ancestor to its child call boosts the highest-scoring $1/5$
of the probability mass at $x^j$. Therefore $u$ was boosted by this
ancestor. 

Since there are strictly more than $D/2$ such ancestors, we can conclude that $u$
must have been boosted strictly more than $D/2$ times before we arrived at the
base-case recursive call. Each signed dimension starts with $1/(2d)$
probability mass, each boost multiplies a probability by $4$, and every
recursive call renormalizes each probability using a factor of $1/(8/5)$. So we
get that
\begin{align*}
p(u) &\ge \frac{1}{2d} \cdot \frac{4^{D/2}}{(8/5)^D} \\
&= \frac{1}{2d} \cdot \frac{2^{D}}{(8/5)^D} \\
&= \frac{(5/4)^D}{2d} > 1,
\end{align*} 
where the final line uses the fact that $D$ was chosen to be larger than
$\log_{5/4}(2d)$. 
But this is a contradiction: we renormalize the probability distribution given
to each child, so we always have $\sum_{u} p(u) = 1$.
\end{proof}

\paragraph{\bf A first look at failed calls.}

Let us now look at a deepest failed call in the recursive call tree, and let
$t$ be the target assigned to this call and $p$ be the probability
distribution. By the argument above, this call cannot be a base-case call. So
it must instead be a non-base case call, and every child of that call
succeeded. 

As we have stated, the contrapositive of Lemma~\ref{lem:median} states that if
a call fails, then more than half of the children are either failed calls, or
successful heavy calls. For our deepest failed call, we know that all the
children succeed, so we can conclude that more than half of the children are
successful heavy calls, with the rest being successful light calls.

So suppose that we draw a bettor $B$ by sampling four signed directions
independently from $p$, taking the correct bets for those directions, and
setting that bettor's threshold $\tau_B = t$. As we have argued, in each
successful heavy call, the expected payoff to $B$ is at least $1/8$. We have
also argued that the expected payoff to any such bettor in a successful light call
is non-negative. 


Let $w_B^{\text{in}}$ denote the wealth of $B$ at the start of the recursive
call, and let $w_B^{\text{out}}$ denote the wealth of $B$ at the end. As
specified in the algorithm, in each round $i$ of betting a fraction $c$ of
bettor $B$'s wealth is given to the child, while $(1 - c)$ is retained by the
parent. The child returns an updated wealth $r^i_B$ for $B$, while the parent
multiplies the remaining wealth by $(1 + (1/16) \cdot g_i(B))$, where we use
$g_i(B)$ to denote the payoff to $B$ in round $i$. 
Hence, if $w_B^i$ denotes the wealth of bettor $B$ after $i$ rounds, we have
$w_B^0 = w_B^{\text{in}}$ and
\begin{align*}
w_B^i &= (1 - c) \cdot \left(1 + \frac{g_i(B)}{16}\right) \cdot w_B^{i-1}  + r^i_B \\
&\ge (1 - c) \cdot \left(1 + \frac{g_i(B)}{16}\right) \cdot w_B^{i-1},  
\end{align*}
where the final inequality holds because the child always returns a
non-negative wealth for every bettor. Thus, we can bound the wealth of bettor
$B$ after $T$ rounds by
\begin{equation*}
w_B^T \ge w_B^{\text{in}} \cdot (1-c)^T \cdot \prod_{i=1}^T \left(1 +
\frac{g_i(B)}{16}\right).
\end{equation*}
Now consider the log-return earned by bettor $B$ after $T$ rounds. The previous
inequality gives the following bound
\begin{equation*}
\ln \left(\frac{w_B^T}{w_B^{\text{in}}}\right) \ge T \cdot \ln(1 - c) + \sum_{i = 1}^T \ln\left(1 +
\frac{g_i(B)}{16}\right).
\end{equation*}
If we now look at the expected log return after the full $T$ rounds of the
algorithm, again drawing $B$ randomly as we
have described, then we get
\begin{align*}
\mathbb{E} \left[
\ln \left(\frac{w_B^{\text{out}}}{w_B^{\text{in}}}\right) \right] 
\ge T \cdot \ln(1 - c) + \sum_{i = 1}^T \mathbb{E} \left[ \ln\left(1 + \frac{g_i(B)}{16}\right) \right].
\end{align*}
If $i$ is a light round then we know that $g_i(B) \ge 0$, and so 
\begin{equation*}
\mathbb{E} \left[ \ln\left(1 + \frac{g_i(B)}{16}\right) \right] \ge \ln 1 = 0.
\end{equation*}
If $i$ is a heavy round then we know that $\mathbb{E} \left[ g_i(B) \right]
> 1/8$. Moreover, it can be verified numerically\footnote{This can be shown
more generally by proving that $\ln(1 + x) \ge x - x^2$ whenever $x \ge
(-1/2)$, which explains where the $1/256$ term comes from.} that $\ln (1 +
x/16) \ge x/16 - 1/256$ for $x \in \{-1, 0, 1\}$. So we have
\begin{align*}
\mathbb{E} \left[ \ln\left(1 + \frac{g_i(B)}{16}\right) \right] 
&\ge \frac{\mathbb{E} \left[g_i(B)\right]}{16} - \frac{1}{256} \\
&> \frac{1/8}{16} - \frac{1}{256} \\
&= \frac{1}{256}.
\end{align*}
There are more than $T/2$ heavy rounds, so summing over the expectations in our
original log-return bound gives
\begin{align*}
\mathbb{E} \left[
\ln \left(\frac{w_B^{\text{out}}}{w_B^{\text{in}}}\right) \right] 
> T \cdot \ln(1 - c) + \frac{T}{2} \cdot \frac{1}{256} \\
= T \cdot \left(\ln (1 - c) + \frac{1}{512}\right).
\end{align*}
The algorithm chooses $c = 2^{-14}$, and it can be verified numerically that
$\ln( 1 - c) + \frac{1}{512} > 0$. 

The point then is that, in expectation, the log-return of a bettor drawn
according to $p$ grows linearly in the number of rounds $T$ used in the call.
Hence their expected wealth multiplier grows exponentially.
This is the main idea that will save us in a failed call: although we pass a
point back to our parent that does not meet our assigned target, this will be
offset by a subset of the correct bettors who gain large amounts of wealth,
relative to what they started with, in
the wealth vector that we pass back alongside the failed point.

\paragraph{\bf Failed calls further up the tree.}

For a non-deepest failed call, we still know that at least half of the rounds
consisted either of a heavy recursive call that succeeded, or a failed
recursive call. The successful heavy calls will cause correct bettors to
receive an expected positive payoff, as usual. 

But now we have to deal with failed child calls as well. These calls return
points that give potentially bad feedback to the bettors in the parent call,
which can cause correct bettors in the parent call to lose wealth. The idea is
that the updated wealth vector from the child will act to offset the wealth
lost by the correct bettors in the parent.

Indeed, for any specific bettor $B$, the parent call sends $c \cdot w_B$ of
their wealth to the child, and the child returns $c \cdot w_B \cdot m_B$, where
$m_B$ is a multiplier capturing the amount won or lost by the bettor in the
recursive call.
After a failed recursive call, the new wealth for a losing bettor $B$ will be
\begin{equation*}
(1 - c) \cdot w_B \cdot \frac{15}{16} + c \cdot w_B \cdot m_B. 
\end{equation*}
Even though only a tiny fraction of $B$'s wealth is passed to the recursive
call, we have already seen that it is possible for the multiplier $m_B$ to
scale exponentially, in expectation, in the number of rounds of the child,
meaning that $B$ could receive a vast amount of wealth back from the child, and
this could be so vast as to offset the $(1 - c) \cdot (15/16)$ multiplier that
it loses in the parent. 

There is a snag in this argument though: our analysis of deepest failing calls
only proved that $m_B$ can become large for some of the bettors
whose threshold $\tau_B$ was equal to the call's target $t$. For light calls,
this is not a problem, because the child inherits the parent's assigned target.
If the call is heavy, however, then the child's target $t'$ can be strictly
larger than the parent's target $t$. So the money needed to offset the losing
bettors with threshold $t$ might instead be returned to bettors with threshold
$t'$. 

The threshold update rules, which have so far been mysterious, exist
specifically to address this problem. We recall three facts.
\begin{itemize}
\item When we construct the set of bettors, we include a bettor for every
possible sequence of four bets and every possible threshold rule $(j, b_t)$. 

\item When a parent call at depth $j$ makes a recursive call, it updates the
threshold $\tau_B$ of every bettor $B$ with the threshold rule $(j, b_t)$ to
$\max(1, s_{b_t}(x))$, where $x$ is the proposed point in the parent call, and 
$s_{b_t}(x)$ is the score of the bet $b_t$ at $x$. 

\item When the proof analyzes a heavy call, it selects the child's target to be
the score of some correct bet at $x$, and this is determined by the pivot that
is chosen by
the proof. 
\end{itemize}
Although the algorithm has no idea what targets $t$ and $t'$ it and its child
will receive, these three facts combine to ensure that, for every correct sequence
of four bets, there will always be a bettor with those exact four bets and
threshold $t'$ participating in the child call. This is because the proof
selects the target $t'$ to be the score of some bet at $x$, and since we cover
all possible threshold rules, the algorithm will activate a bettor in the child
call with the threshold $t'$ chosen by the proof.

We will need to keep track of how much the child's multiplier contributes to
the parent's log return. 
Suppose that bettor $B$ receives payoff $g_B$ in some round.
For each bettor $B$, we use $A_B = (1 - c) \cdot (1 + g_B/16)$ to denote the
wealth multiplier to bettor $B$ in the parent call, and we note that $A_B < 2$
since $g_B$ is at most $1$. So the overall wealth multiplier for $B$ is
\begin{equation*}
A_B + c \cdot m_B > A_B \cdot \left(1 + \frac{c}{2} \cdot m_B \right),
\end{equation*}
where we are using the fact that $A_B < 2$. 
So the parent's log return is at least
\begin{equation*}
\ln(A_B) + \ln \left(1 + \frac{c}{2} \cdot m_B \right).
\end{equation*}
Here the second additive term is what allows us to potentially compensate for the
negative log-return arising from $A_B$ when the bettor loses in the parent call.

\paragraph{\bf The inductive property.}
We are now ready to formally treat every failed call that occurs in the
recursive call tree.  We will use $C$ to refer to a specific recursive call,
and we will use $t(C)$ and $p(C)$ to refer to $C$'s target and probability
distribution. We also use $\depth(C)$ to give the depth of the recursive call,
where the main call has depth $0$. We use $T_C$ to denote the number of rounds
used by the call $C$, where $T_C = r_0$ for the main call and $T_C = r$ for the
other internal calls.

Recall that the definition of a heavy call left the choice of
pivot open. This choice will now matter for the proof, and as we have seen, the
choice of pivot determines a specific threshold rule whose bettors will receive
high multipliers from a failed child call. We formalize this notion by
defining, for each call $C$, the threshold rule $R(C)$ that the proof will assign
to it. 
\begin{itemize}
\item For the main call $C$, we define $R(C)$ to be the default threshold rule.
\item When a parent $C$ makes a light call to a child $C'$, we define $R(C') = R(C)$,
so the child copies its parent. 
\item When a parent $C$ makes a heavy call to a child $C'$, let $u = (i,
\sigma)$ be the signed coordinate that the proof chooses as a pivot. We define
$R(C') = (\depth(C), (i, h_i, \sigma))$ to be the threshold rule at the depth
of the parent that has a correct bet for $u$. 
\end{itemize}
The idea is that the proof will use $R(C)$ to keep track of the bettors who
correctly guessed the pivot that was used in the most recent heavy call. The
rule itself is still under-determined at this stage, since it depends on the
choice of pivots in each of the heavy calls, and we have not yet specified
those. The lemma that we are about to state will explicitly choose the pivots,
thereby finally fixing the threshold rule for the proof.

Next the proof defines a \emph{proof weight} $\pi_B$ for each bettor $B$, with
the idea being that the proof weight of a bettor tells us how much the return
earned by $B$ matters for the analysis at $C$.
For each bettor $B$, we define $q_B(C)$ to be the probability that sampling
four independent correct bets in sequence according to $p(C)$ gives us exactly
the sequence of bets
held by $B$. We then define bettor $B$'s proof weight at the call $C$ to
be 
\begin{equation*}
\pi_B(C) = \begin{cases}
q_B(C), & \text{$B$ has the threshold rule $R(C)$,} \\
q_B(C) \cdot p(C)(i, \sigma) \cdot 2^{\depth(C) - j} & \text{$B$ has threshold rule $(j, (i, h_i, \sigma))$ and $j \ge \depth(C)$,} \\ 
0 & \text{otherwise.}
\end{cases}
\end{equation*}
The first case captures the bettors that the proof is tracking in the current
call $C$, who are given full weight. The second case captures the bettors who
are not actively betting in $C$, but who may become active during the child
calls from $C$. These are the bettors that may return with a large multiplier
during a failed heavy call, and so we track them in the analysis of $C$ as
well.

We write $w^{\text{in}}_B(C)$ to denote the wealth of bettor $B$ at the start of the call
$C$, and $w^{\text{out}}_B(C)$ to denote their wealth at the end. We
define
\begin{equation*}
m_B(C) = \frac{w^{\text{out}}_B(C)}{w^{\text{in}}_B(C)}
\end{equation*}
to be the multiplier earned by bettor $B$ during the call $C$, and 
\begin{equation*}
L_B(C) = \ln \left(1 + \frac{c}{2} \cdot m_B(C) \right)
\end{equation*}
to be the amount that is guaranteed to be contributed by $C$ to its parent's
log return. 

The following lemma gives the key inductively proved property for failed
recursive calls. It states that, if we choose the pivots for the heavy calls
carefully, then we can ensure that the weighted log-returns from a failed call
scale at least linearly in the number of rounds of that call. 

The proof of the following lemma is given in Appendix~\ref{app:fail}.

\begin{lemma}
\label{lem:fail}
There exists a constant $\alpha > 0$ such that, on every possible input to the
algorithm we can choose pivots for each of the heavy calls so that, for
every failed internal call $C$ we have
\begin{equation*}
\sum_{B \in \mathcal{B}} \pi_B(C) \cdot L_B(C) \ge \alpha \cdot T_C.
\end{equation*}
\end{lemma}

\paragraph{\bf Why the main call succeeds.}

We choose the number of rounds $r_0$ in the main call $C$ of the
algorithm so that $r_0$ is the smallest odd integer satisfying $r_0 \ge r$ and
\begin{equation*}
r_0 > \frac{3}{\alpha} \cdot \ln (1 + |\mathcal{B}|).
\end{equation*}
By definition, each bettor is given wealth $w_B^{\text{in}}(C) = 1$ at the
start of the main call, and so the total wealth at the start is
$|\mathcal{B}|$. Recall that each round proposes a balanced point $x$, and this
means that the total amount of wealth cannot increase in any round of the
algorithm in the $(1 - c)$ fraction of the wealth that is kept by the main call. All
recursive calls also only ever propose balanced points, so a simple inductive
argument can be used to show that if the main algorithm sends $c \cdot w$ of
its current weights $w$ to a child call, it will receive a weight vector $w'$
from the child satisfying $\sum_{B \in \mathcal{B}} w'_B \le c \cdot
\sum_{B \in \mathcal{B}} w_B$. 
So we have 
\begin{equation*}
\sum_{B \in \mathcal{B}} w^{\text{out}}_B(C) \le 
\sum_{B \in \mathcal{B}} w^{\text{in}}_B(C) =
|\mathcal{B}|.
\end{equation*}
Moreover, the multiplier $m_B(C)$ for each bettor is equal to
$w_B^{\text{out}}(C)/w_B^{\text{in}}(C) = w_B^{\text{out}}(C)$.

This implies that, for any bettor $B$, we have $m_B \le |\mathcal{B}|$, because
otherwise that bettor would have more wealth than the entire system. This
implies that 
\begin{align*}
L_B(C) &\le \ln \left(1 + \frac{c}{2} \cdot |\mathcal{B}| \right)  \\
&\le \ln \left(1 + |\mathcal{B}| \right) 
\end{align*}

Let us now consider the proof weights $\pi_B(C)$ that the main call assigns to
the bettors. 
\begin{itemize}
\item The first case of the definition of $\pi_B(C)$ assigns weight $\pi_B(C) =
q_B(C)$ for each bettor that has a default threshold rule. Since $q_B(C)$ can
be viewed as a probability distribution over the default-rule bettors, the total
amount of weight assigned to these bettors is $1$. 

\item The second case of the definition of $\pi_B(C)$ assigns a weight of
$q_B(C) \cdot p(C)(i, \sigma) \cdot 2^{-j}$ to a set of bettors, where for each
$j \ge 0$ the product of $q_B(C)$ and $p(C)(i, \sigma)$ can be viewed as a
probability distribution over that set of bettors with depth $j$ that are
assigned non-zero proof weight. So the total amount of weight assigned by this
case is at most $\sum_{j = 0}^{D-1} 2^{-j} < 2$. 
\end{itemize}
In total then, we have that $\sum_{B \in \mathcal{B}} \pi_B \le 3$.

Now suppose that the main call failed. Then we can apply Lemma~\ref{lem:fail}
to argue that 
\begin{equation*}
\sum_{B \in \mathcal{B}} \pi_B(C) \cdot L_B(C) \ge \alpha \cdot r_0.
\end{equation*}
Using our bounds for $\sum_{B \in \mathcal{B}} \pi_B$ and $L_B(C)$ and then rearranging gives
\begin{equation*}
r_0 \le \frac{3}{\alpha} \cdot \ln (1 + |\mathcal{B}|).
\end{equation*}
But this contradicts our choice of $r_0$, so we can conclude that the main call
must succeed. 

Recall that a call $C$ succeeds when the point $y$ returned by $C$ satisfies
$\| y - h \|_\infty \le t$, where $t$ is the target assigned by the proof to
$C$. The main call is assigned a target of $1$, so it must return a point $y$
satisfying $\| y - h \|_\infty \le 1$. So, once the main call has terminated,
we can use Lemma~\ref{lem:finish} to find $h$ using one more query to $f$.

\subsection{Representing the bettors}
\label{sec:bettors}

We have deferred describing how the set $\mathcal{B}$ of bettors will be
represented during the algorithm. The set $\mathcal{B}$ is exponentially sized,
so we cannot represent it explicitly. In this section we will show that the set
can be represented in a succinct way.

\paragraph{\bf The idea.}

Let us temporarily imagine that all bettors have exactly one bet and the
default threshold rule. Consider a bettor $B$ who holds the bet $(i, a, +)$,
and suppose that the algorithm proposed the point $x$. The score for bettor
$B$'s bet is then $a - x_i$, and
under the betting rules,
there are three possible outcomes for $B$.
\begin{itemize}
\item If $a - x_i < 1$ then $B$ passes.
\item If $a - x_i = 1$ then $B$ ties between playing and passing.
\item If $a - x_i > 1$ then $B$ plays their bet.
\end{itemize}
When the algorithm finishes the round, the bettor receives their payoff and
updates their wealth.

The key point is that all bettors make this same calculation, and are then
treated in the same way by the algorithm. All bettors with $a - x_i < 1$ pass,
all bettors with $a - x_i = 1$ tie, and all bettors with $a - x_i > 1$ play.
This divides the bettors into three distinct classes, and every bettor in the
same class receives exactly the same wealth update at the end of the round.
Moreover the boundaries of the classes are defined by an inequality on $a -
x_i$.

When the algorithm then proposes a second point $x'$, we can run the same
analysis again. We get three more inequalities $a - x'_i < 1$, $a - x'_i = 1$,
and $a - x'_i > 1$. Crucially, these three new inequalities
sub-divide only one of the three existing classes. For example if $x'_i > x_i$
then the score satisfies $a - x'_i < a - x_i$, so every bettor who passed or tied on $x$ will pass
on $x'$. Only the class of bettors who played at $x$ needs to be sub-divided for
$x'$. The end result is that after $T$ rounds, we need to keep track of at most
$2T + 1$ distinct classes.

This description so far has considered bettors with a $+$ sign in dimension $i$. There
will be bettors with $-$ sign bets in dimension $i$, and bettors that consider
other dimensions. Each of these bettors can also be categorized into classes in
the same way. So in this imaginary one-bet setting, the algorithm would only
need to keep track of $2d \cdot (2T + 1)$  distinct classes of bettors.

The idea to split regions into distinct classes via hyperplanes has also been
used before to obtain a sub-exponential algorithm for
$L_\infty$-contraction~\cite{FeodorovHaslebacher2026}. The key difference here
is that we split the bettors into classes using constantly many guessed values
per bettor, and that enables us to maintain polynomially many classes.

\paragraph{\bf Four-bet bettors.}

Let us move closer to reality and now suppose that all bettors have exactly
four bets, as in the real algorithm, but that each bettor still has the default
threshold of $1$. Suppose that each bettor keeps their bets in an ordered list,
and consider the set of bettors 
whose lists
\begin{equation*}
\left\langle (i_1, a_1, \sigma_1), (i_2, a_2, \sigma_2), (i_3, a_3, \sigma_3),
(i_4, a_4, \sigma_4) \right\rangle
\end{equation*}
agree on all dimensions $i_j$ and signs $\sigma_j$. 
We argue that we can sub-divide this set of bettors into classes as we did
before.

The difficulty now comes from the fact that the betting rule considers only
bets that have a maximum score. Let $s_1$ through $s_4$ denote the scores of
the four bets, and set $s_0 = 1$ to be the threshold score. Let $S$ be the set
of indices that maximize $s_i$. The betting rule states the following.
\begin{itemize}
\item If $S = \{0\}$ then no bet met the scoring threshold, and the bettor
passes.
\item If $0 \in S$ and at least one index $j \ne 0$ is in $S$, then the bettor
ties.
\item Otherwise $S$ contains the indices of the bets with maximal score, and
that score exceeds the threshold, in which case the bettor plays those bets.
\end{itemize}
So the behaviour of the bettor is entirely determined by $S$, and there are
at most $31$ distinct possibilities for $S$, since it cannot be empty.

For any given value of $S$, we can write inequalities defining the conditions
under which that value will appear. For example, if $S = \{1, 3\}$, then we get
the inequalities $s_1 = s_3$, $s_1 > 1$, $s_1 > s_2$, and $s_3 > s_4$.
Indeed, the defining inequalities for any non-empty set $S$ are always of the
form $s_j \bowtie s_k$ for $\bowtie \; \in \{=, >\}$, or $s_j \bowtie 1$ for
$\bowtie \; \in \{<, = , >\}$. 

The score $s_j$ for a proposed point $x$ can be written as $s_j = \sigma_j
\cdot (a_j - x_{i_j})$, where $\sigma_j$ is interpreted as $+1$ or $-1$ according
to its sign. So an inequality $s_j < s_k$ can be rewritten as 
\begin{equation*}
\sigma_j a_j - \sigma_k a_k < \sigma_j x_{i_j} - \sigma_k x_{i_k},
\end{equation*}
while an inequality $s_j < 1$ can be rewritten as
\begin{equation*}
\sigma_j a_j < 1 + \sigma_j x_{i_j}.
\end{equation*}
The values of $\sigma_j x_{i_j} - \sigma_k x_{i_k}$ and $1 + \sigma_j x_{i_j}$ are fixed
once $x$ has been proposed. 

So we can keep track of ten partitions of $\{k \in \ints \; : \; -2n \le k \le
2n\}$ that store the
right-hand sides of these inequalities. That is, we keep four partitions that
store right-hand sides for $\sigma_1 a_1$ through $\sigma_4 a_4$, and we keep
track of six more partitions that store right-hand sides for $\sigma_j a_j -
\sigma_k a_k$ for the $\binom{4}{2}$ distinct choices for $j$ and $k$. After
each proposed point $x$ we add three extra regions to $\sigma_j a_j$ consisting
of the points less than, equal to, or greater than $1 + \sigma_j x_{i_j}$.
Likewise, we add three extra regions to $\sigma_j a_j - \sigma_k a_k$ using the
value $\sigma_j x_{i_j} - \sigma_k x_{i_k}$ in the same way.

As in the one-bet case, adding the three extra regions in fact just sub-divides
at most one existing region in each partition into at most three new regions,
with all other regions being left unchanged. So after $T$ rounds, each
partition contains at most $2T + 1$ regions as before. 

The sequence of sets $S$ seen by each bettor can be determined by inspecting
the inequalities that we have laid out, and so each bettor can be assigned one
region from each of the ten partitions that describes their entire history.
Moreover, all bettors that share the same ten regions will have experienced
exactly the same history. Thus, we can sub-divide the bettors into classes by
considering every possible way of drawing ten regions. There are at most
$(2T + 1)^{10}$ ways of doing this, which gives us that many distinct classes. 

We have so far described the set-up for bettors whose four bets share the same
signed directions. Each sequence of four signed directions will be treated
independently in the same way. There are at most $(2d)^4$ sequences of four
signed directions, which gives us at most $(2d)^4 \cdot (2T + 1)^{10}$ classes
in total.

\paragraph{\bf Dealing with non-default threshold rules.}

We have now dealt with the scenario in which all bettors have the default
threshold of $1$. However, the real algorithm has bettors with threshold rules
$(j, b_t)$, where $j$ is a depth and $b_t$ is a bet. As described in the
algorithm, these bettors always pass whenever the recursive depth is less than
or equal to $j$, but they do participate in deeper recursive calls. 

In a recursive call of depth $k$, all bettors with rules $(j, b_t)$
where $j \ge k$ pass, and so we do not need to subdivide any of their regions.
We can handle the bettors with $j < k$ in a similar way to what we have done so
far. Recall that any such bettor $B$ has had their threshold changed to $\tau_B
= \max(1, s_{b_t}(z))$, where $z$ is the point proposed by the ancestor call at
depth $j$.

We define the score $s_5 = s_{b_t}(z)$, and consider it alongside the scores
$s_1$ through $s_4$ from the previous section. Five new inequalities are enough
to determine the behaviour of $B$. 
\begin{itemize}
\item If $s_5 \le 1$, then the bettor's threshold is $1$, and the argument from
the previous section applies.
\item If $s_5 > 1$, then $s_5$ is the betting threshold. Comparing $s_1$
through $s_4$ with $s_5$ then determines whether the bettor passes, ties, or
plays. 
\end{itemize}
Following the approach from the previous section, if we have $b_t = (i_5, a_5,
\sigma_5)$ we can add partitions for $1 + \sigma_5 z_{i_5}$ and $\sigma_j
x_{i_j} - \sigma_5 z_{i_5}$ alongside the partitions that we have already
defined, giving fifteen partitions in total. Now each
combination of fifteen regions specifies the entire history of a bettor with a
threshold rule $(j, b_t)$. There are $D$ possible values for $j$, and we also
have bettors with default rules as well. 
Combining all of these possibilities gives at most
$(D + 1) \cdot (2d)^5 \cdot (2T + 1)^{15}$ classes in total.

\paragraph{\bf Recursive calls.}

We have so far only dealt with a single betting round, and ignored the
recursive call that is made during that round. The algorithm passes its current
representation of the bettors to the child, and the child returns a new
representation of the bettors. As we have argued, each round of betting
sub-divides at most one region in each of the 15 partitions, and this holds
true no matter where in the recursive call tree we are. Thus, the partitions
passed back to the parent will be a subdivision of the partitions passed in.

This means that, when the parent updates the wealth of the bettors at the end
of the betting round, each class of bettors that existed before the recursive
call will be represented as a union of classes passed back from the child. So
the wealth update can be implemented efficiently.

Moreover, the existing argument about the number of classes still applies. So if
there are $T$ betting rounds across all calls made during the algorithm, then
there will be at most $(D + 1) \cdot (2d)^5 \cdot (2T + 1)^{15}$ classes at the
end of the algorithm.

\paragraph{\bf Finding a balanced point.}

The only other thing that we must consider is that we must be able to find a
balanced point at the start of each betting round. Recall that
Lemma~\ref{lem:balanced} states that any minimizer of the function $\Phi$ is a
balanced point, so we need to compute such a minimizer in polynomial time given
our current representation of the bettors. 

The following lemma states that we can compute $\Phi(u)$ for some point $u \in
[1, n]^d$. Here we are extending $\Phi$ from the integer domain to the
rationals, which is not a problem, as the scores and payoffs used to define
$\Phi$ all extend to this domain.

The proof of the following lemma is given in Appendix~\ref{app:potential-oracle}.

\begin{lemma}
\label{lem:potential-oracle}
In every round of the algorithm, given a rational point $u \in [1, n]^d$, there is a
polynomial-time algorithm that computes $\Phi(u)$ and a vector $g \in
\mathbb{Q}^d$ such that $\Phi(x) \ge \Phi(u) + g \cdot (x - u)$ for every
vector $x \in [1, n]^d$.
\end{lemma}

The second point of the lemma gives us a separation oracle for the problem of
finding a minimizer of $\Phi$. Suppose we wish to know whether there exists a
point $x$ such that $\Phi(x) \le H$. If $\Phi(u) > H$, then every point $x$ for
which $\Phi(x) \le H$ satisfies 
\begin{equation*}
\Phi(u) + g \cdot (x - u) \le \Phi(x) \le H,
\end{equation*}
meaning that it must lie in the half-space
\begin{equation*}
g \cdot (x - u) \le H - \Phi(u).
\end{equation*}
Since $H - \Phi(u) < 0$, the point $u$ violates this inequality.

This enables us to use the ellipsoid method to find a minimizer of $\Phi$.
Specifically, in our setting we are able to use the algorithm of Gr{\"o}tschel,
Lov{\'a}sz, and Schrijver~\cite{GLS1993}, which yields the running time given
in the following lemma.

The proof of the following lemma is given in Appendix~\ref{app:lp}.

\begin{lemma}
\label{lem:lp}
Let $b = \lceil \log (n + 1) \rceil$ and $L = 1 + T + d \cdot b$, where $T$ is
the number of proposals made so far in the algorithm. The current round can find
a balanced point using $O((d+1)^{14} \cdot (T + 1)^{15} \cdot L^5)$
bit operations and zero queries to $f$.
\end{lemma}

\subsection{The overall result}

We can now state the overall result. First let us determine the total number of
rounds of the algorithm. Each child call from the main algorithm is the root of
a tree with branching factor $r$, and depth $D - 1$, and so it is responsible
for $O(r^{D-1})$ rounds of betting. The root makes $r_0$ such recursive calls,
so a total of $O(r_0 \cdot r^{D-1})$ rounds occur in total. 

Recall that we fixed $D$ to be the smallest odd integer greater than
$\log_{5/4}(2d)$, which means that $D - 1 \le \log_{5/4}(2d) + 1$. We also
fixed $r = 2^{19} + 1$. So the total number of rounds can be written as
\begin{align*}
O(r_0 \cdot r \cdot (2^{19} + 1)^{\log_{5/4}(2d)}) 
&= O(r_0 \cdot (2d)^{\log_{5/4}(r)}) \\
&= O(r_0 \cdot d^{60}),
\end{align*}
where the first step uses the fact that $r$ is constant, and the second uses
the fact that $\log_{5/4}(r) \approx 59.019 < 60$. 

We chose $r_0$ to be the smallest odd integer satisfying $r_0 \ge r$ and $r_0 > (3/\alpha) \cdot
\ln (1 + |\mathcal{B}|)$, where $\alpha$ is constant, so $r_0 = O(\log (1 +
|\mathcal{B}|))$. Recall that the size of the bettor pool $\mathcal{B}$ is $q^4
\cdot (1 + D \cdot q)$ where $q = 2 \cdot d \cdot \lfloor n/2 \rfloor$.
The loose bounds $q = O(d\cdot n)$ and $D = O(d \cdot n)$ both hold, and
substituting them in gives 
$|\mathcal{B}| = O((dn)^4 \cdot (1 + (dn)^4)) = O((dn)^8)$ so we get
\begin{align*}
O(\log (1 + |\mathcal{B}|)) &= O(\log (2 \cdot |\mathcal{B}|)) \\
& = O(\log((dn)^8)) \\
& = O(\log(dn)).
\end{align*}

So the total number of rounds $T$ is $O(d^{60} \cdot \log (dn))$. The
algorithm makes one query to $f$ for each betting round, and one final query at
the end to determine the hidden vector $h$. So $h$ can be found in 
$O(d^{60} \cdot \log (dn))$ queries to $f$.

For the time complexity of the algorithm, we must account for the time spent
finding a balanced point. If we set $s = d + \lceil \log (n + 1) \rceil$ then
we have $T = O(s^{61})$ and $L = 1 + T + d \cdot \lceil \log (n + 1) \rceil =
O(s^{61})$ as well. Using the bound of $O((d+1)^{14} \cdot (T + 1)^{15} \cdot
L^5)$ from Lemma~\ref{lem:lp} gives us $O(s^{14 + 15 \cdot 61 + 5 \cdot 61}) =
O(s^{1234})$ bit operations. This bound also easily covers the time spent on
all other operations of a round, including maintaining the representation of
the bettor pool $\mathcal{B}$, and the taking of medians when calls return.
Since there are $T$ rounds in total, we get $O(s^{1234 + 61}) = O(s^{1295})$
bit operations in total during the whole run of the algorithm.

So we have the following theorem.
\begin{theorem}
\label{thm:main}
The $L_{\infty}$-norm hidden vector problem on a $d$-dimensional grid of width
$n$ can be solved using $O(d^{60} \cdot \log (dn))$ queries to $f$ and $O((d +
\log n)^{1295})$ bit operations.
\end{theorem}

\section{Application to the $L_\infty$-norm contraction problem}
\label{sec:contraction}

\paragraph{\bf A more refined hidden vector problem.}

The polynomial-time algorithm solves the $L_\infty$ hidden-vector problem
defined in Section~\ref{sec:hvp}. However, for $L_\infty$-contraction, it will
be useful to have a more refined problem to reduce to, which we define as
follows.

\begin{definition}[Multi-solution $L_\infty$-HV problem]
We are given Boolean circuits $f : G_{n, d} \to \{-,+\}^d$ and $V : G_{n, d} \to \{0,
1\}$ with the promise that there exists a vector $h \in G_{n, d}$ such that
\begin{itemize}
\item every coordinate of $h$ is even,
\item $V(h) = 1$, and
\item $f$ satisfies the requirements of an $L_\infty$-norm oracle for $h$ at
every point $x$ such that $V(x) = 0$.
\end{itemize}
We must find a point $x \in G_{n, d}$ such that $V(x) = 1$. 
\end{definition}

The extra circuit $V$ defines what an acceptable solution is. It is promised
that the hidden vector $h$ is an acceptable solution, and that $f$ is an
$L_\infty$-norm oracle for $h$ at every point $x$ for which $V(x) = 0$. But $V$
actually allows other points to count as acceptable solutions as well, and $f$
is not required to follow the rules of an $L_\infty$-norm oracle at any point
for which $V(x) = 1$.

Our algorithm can easily be adapted to solve the multi-solution $L_\infty$-HV
problem. Simply run the algorithm on the instance. Whenever the
algorithm makes a query to $f$ at some point $x$, first check whether $V(x) =
1$. If so terminate immediately and return $x$. If the algorithm never
terminates in this way then every query made to $f$ is at a point for which $f$
is required to act as an $L_\infty$-norm oracle for $h$, and so the algorithm
will recover $h$ exactly. Either way, the algorithm returns a point $x$
satisfying $V(x) = 1$.

\paragraph{\bf Reducing from the $L_\infty$ contraction problem.}

In the $L_\infty$ contraction problem we are given a function $g : [0, 1]^d \to
[0, 1]^d$ presented as a Boolean circuit, a contraction factor $\lambda \in [0,
1)$, and an $\eps > 0$. The task is to find an $\eps$-approximate fixed point,
which is a point $x \in [0, 1]^d$ such that $\| x - g(x) \|_\infty \le \eps$.

We can reduce this problem to the multi-solution $L_\infty$-HV problem in the
following way. First select a grid width $\delta = 2^{-k}$ for the smallest
value of $k$ such that $2^{-k} \le (1 - \lambda) \cdot \eps / 16$. Then set $n
= 2^k + 1$. 
We then consider the grid $G_{n, d}$, and each point $x \in G_{n,
d}$ can be mapped to a corresponding point in $[0, 1]^d$ by the translation
$t(x) = (x - \mathbf{1}) \cdot \delta$, where $\mathbf{1}$ is the all $1$s
vector.

We suppose that the Boolean circuit that computes $g$ takes as input a rational
point $x \in [0, 1]^d$ and a precision $m$, and outputs a rational point $y$
such that $\| y - g(x) \|_\infty \le 2^{-m}$. Moreover, we require that the
inputs to the circuit have enough precision to encode $t(x)$ for every $x \in
G_{n, d}$, and also to encode $k$ as the value for $m$.

The functions $f$ and $V$ of the multi-solution $L_\infty$ hidden vector
problem do the following on input $x \in G_{n, d}$. 
\begin{itemize}
\item First compute $y = g(t(x))$ with precision $k$. 
\item If $\| y - t(x) \|_\infty \le \eps/2$, then set $V(x) = 1$. The function
$f$ can output arbitrary values at $x$.
\item Otherwise, set $V(x) = 0$ and set $f(x)_i = +$ if $y_i \ge t(x)_i$ and
$f(x)_i = -$ if $y_i < t(x)_i$. 
\end{itemize}
It is straightforward to show that if $V(x) = 1$, then $t(x)$ is an
$\eps$-approximate fixed point of $g$: we have that $\|y - t(x) \|_\infty \le
\eps/2$, and we have $\|y - g(t(x)) \|_\infty \le 2^{-k} = \delta < \eps/2$, and therefore
$\|t(x) - g(t(x)) \|_\infty < \eps$.

We must also show that $f$ satisfies the promise of a multi-solution
$L_\infty$-HV problem. Let $y^*$ be the unique fixed point of $g$, which exists
via Banach's theorem~\cite{Banach}. We take $h$ to be a point in $G_{n, d}$
that has even coordinates and minimizes $\| t(h) - y^* \|_\infty$. Let $h' =
t(h)$ be the corresponding point in $[0, 1]^d$. 

We must argue that $V(h) = 1$. To see why, first observe that
\begin{align*}
\| g(h') - h' \|_\infty &\le \| g(h') - y^* \|_\infty + \| h' - y^* \|_\infty \\
& \le \lambda \cdot \| h' - y^* \|_\infty + \| h' - y^* \|_\infty \\
& \le 2 \cdot \delta,
\end{align*}
where the first line is the triangle inequality, and the last line uses the
fact that the rounding used to obtain $h$ can move $y^*$ at most $\delta$ away
from where it truly lies. If $y$ is the value of $g(h')$ computed with
precision $k$ that is used by $V$, then $\| y - g(h') \|_\infty \le 2^{-k} = \delta$. So $\| y - h'
\|_\infty \le 3 \cdot \delta < \eps/2$. So our definition will set $V(h) = 1$. 

We must also argue that $f$ is an $L_\infty$-norm oracle for $h$. Let $x \in
G_{n, d}$ be a point with $V(x) = 0$, let $x' = t(x)$ be the corresponding point in $[0,
1]^d$, and let $y$ be the approximation of $g(x')$ computed by $f$. 
It suffices to show that $\|y - h'\|_\infty < \| x' - h' \|_\infty$, since that
implies that $| y_i - h'_i | < | x'_i - h'_i |$ for every dimension $i$ such
that $| x'_i - h'_i| = \| x' - h' \|_\infty$, which forces $f$ to obey the
rules of an $L_\infty$-norm oracle at $x$. Using a three-way triangle
inequality we have
\begin{equation*}
\| y - h' \|_\infty \le \| y - g(x') \|_\infty + \| g(x') - g(h') \|_\infty +
\| g(h') - h' \|_\infty.
\end{equation*}
We have $\| y - g(x') \|_\infty \le 2^{-k} = \delta$ by construction, we have
$\| g(x') - g(h') \|_\infty \le \lambda \cdot \| x' - h' \|_\infty$ because $g$
is a $\lambda$ contraction, and we have already shown that $\| g(h') - h'
\|_\infty \le 2 \cdot \delta$. So we can conclude that 
\begin{equation*}
\| y - h' \|_\infty \le \lambda \cdot \| x' - h' \|_\infty + 3 \cdot \delta.
\end{equation*}

Suppose for the sake of contradiction that we had 
$\|y - h'\|_\infty \ge \| x' - h' \|_\infty$. Then we can use this
inequality and rearrange to obtain
\begin{equation*}
\| y - h' \|_\infty \le \frac{3 \cdot \delta}{1 - \lambda}.
\end{equation*}
But now 
\begin{equation*}
\| y - x' \|_\infty \le \| y - h' \|_\infty + \| x' - h' \|_\infty \le 2 \cdot \frac{3
\cdot \delta}{1 - \lambda} < \eps/2,
\end{equation*}
which implies that $V(x) = 1$, a contradiction.

This completes the reduction. We can apply Theorem~\ref{thm:main} to give us the following.

\begin{theorem}
There is an algorithm that finds an $\eps$-approximate fixed point of a
contraction map $g$ with contraction factor $\lambda$ using polynomially many
queries to $g$, and polynomial time in the input size of the problem.
\end{theorem}

\bibliographystyle{alphaurl}
\bibliography{references}

\newpage
\appendix

\section{Proof of Lemma~\ref{lem:balanced}}
\label{app:balanced}

The key is to use the fact that every bet value $a$ is even: move the even
coordinates of $x$ and the odd coordinates of $x$ separately. This prevents a
bet just below the maximum score from overtaking the winning bets.

\begin{proof}
Fix a minimizer $x \in G$ of $\Phi$, and let $v \in \{-,+\}^d$ be arbitrary.
Write $\delta_i = 1$ if $v_i = +$, and $\delta_i = -1$ if $v_i = -$. We will
show that
\begin{equation*}
\sum_{B \in \mathcal{B}} w_B \cdot \payoff(B, x, v) \le 0.
\end{equation*}
Recall that all thresholds $\tau_B$ are positive integers: this holds
initially and is preserved by the threshold update rule.

For each $r \in \{0,1\}$, define $y^{(r)} \in G$ by moving only the
coordinates of $x$ with parity $r$ one step in the direction prescribed by
$v$, whenever that step stays in the grid:
\begin{equation*}
y_i^{(r)} = \begin{cases}
x_i + \delta_i & \text{if $x_i \equiv r \pmod 2$ and $1 \le x_i + \delta_i \le n$,} \\
x_i & \text{otherwise.}
\end{cases}
\end{equation*}

Fix a bettor $B$, and abbreviate
\begin{equation*}
M = M_B(x), \qquad \tau = \tau_B, \qquad p = \payoff(B, x, v).
\end{equation*}
Let $r_B \in \{0,1\}$ be the parity of $M$. We claim that
\begin{equation}
\label{eqn:balanced-bettor}
U_B(y^{(r_B)}) - U_B(x) \le -p,
\qquad
U_B(y^{(1-r_B)}) - U_B(x) = 0.
\end{equation}

To prove the claim, first observe that, because every bet value $a$ is even,
every bet $b = (i, a, \sigma)$ satisfies
\begin{equation}
\label{eqn:balanced-parity}
s_b(x) \equiv x_i \pmod 2.
\end{equation}
Thus every bet attaining the maximum score $M$ concerns a coordinate of
parity $r_B$. Also, either of our moves changes any individual score by at
most one.

Consider the move to $y^{(1-r_B)}$. All bets attaining $M$ retain their
scores. Any bet whose score changes has parity different from $M$, so its
original score is at most $M - 1$, and its new score is at most $M$.
Consequently,
\begin{equation*}
M_B(y^{(1-r_B)}) = M,
\end{equation*}
which proves the second part of~\eqref{eqn:balanced-bettor}.

Now consider the move to $y^{(r_B)}$. There are three cases.
\begin{itemize}
\item \textbf{If $M < \tau$,} integrality gives $M + 1 \le \tau$. Since no
score increases by more than one, both $U_B(x)$ and $U_B(y^{(r_B)})$ are zero.
The bettor's payoff is also zero.

\item \textbf{If $M \ge \tau$ and at least one played bet loses,} then
$p = -1$. Since the maximum score increases by at most one,
\begin{equation*}
U_B(y^{(r_B)}) - U_B(x) \le 1 = -p.
\end{equation*}

\item \textbf{If $M \ge \tau$ and every played bet wins,} then every bet
attaining $M$ has its sign equal to $v_i$, so moving its coordinate in
direction $\delta_i$ decreases its score by one. This move is feasible: a
winning $+$ bet with positive score has $a - x_i > 0$, hence $x_i < n$; a
winning $-$ bet with positive score has $x_i - a > 0$, hence $x_i > 1$.

Every maximizing bet therefore has new score $M - 1$. A nonmaximizing bet on
a coordinate of parity $r_B$ has original score at most $M - 2$,
by~\eqref{eqn:balanced-parity}, so its new score is at most $M - 1$. A bet on
a coordinate of the other parity does not move and already has score at
most $M - 1$. Hence
\begin{equation*}
M_B(y^{(r_B)}) \le M - 1.
\end{equation*}
If $M > \tau$, this decreases $U_B$ by at least one, and $p = 1$. If
$M = \tau$, both the new potential contribution and the payoff are zero. In
either case,
\begin{equation*}
U_B(y^{(r_B)}) - U_B(x) \le -p.
\end{equation*}
\end{itemize}

This proves~\eqref{eqn:balanced-bettor}. Adding its two inequalities,
multiplying by $w_B$, and summing over all bettors gives
\begin{equation*}
\Phi(y^{(0)}) + \Phi(y^{(1)}) - 2\Phi(x)
\le -\sum_{B \in \mathcal{B}} w_B \cdot \payoff(B, x, v).
\end{equation*}
Since $x$ minimizes $\Phi$ over $G$, and both $y^{(0)}$ and $y^{(1)}$ belong
to $G$, the left-hand side is nonnegative. Therefore
\begin{equation*}
\sum_{B \in \mathcal{B}} w_B \cdot \payoff(B, x, v) \le 0.
\end{equation*}
As $v$ was arbitrary, $x$ is balanced.
\end{proof}

\section{Proof of Lemma~\ref{lem:fail}}
\label{app:fail}

Lemma~\ref{lem:fail} holds with the explicit constant
\begin{equation*}
\boxed{\alpha = 2^{-10}.}
\end{equation*}
The proof uses $r_0 \ge r$, as stipulated immediately after the lemma. A
suitable pivot rule is to \emph{choose an eligible pivot with the largest
score}.

The main point is that if a heavy child fails under this choice, then it
would also fail under every other eligible pivot. We can therefore average
the inductive bounds over those pivots and compare the resulting proof
weights with the parent's proof weights.

\begin{proof}
Set
\begin{equation*}
c = 2^{-14}, \qquad r = 2^{19} + 1, \qquad
\alpha = 2^{-10}, \qquad K = 2^{12}.
\end{equation*}
We induct upwards through the recursion tree. More precisely, the inductive
assertion applies to any call whose ancestors have already received
admissible proof assignments. This allows us to apply the assertion to a
child under different possible choices of its parent's pivot.

Lemma~\ref{lem:base-case} shows that base-case calls always succeed, so
there is nothing to prove at depth $D$.

Fix an internal call $C$, and write
\begin{equation*}
k = \depth(C), \qquad p = p(C), \qquad
t = t(C), \qquad T = T_C, \qquad \pi_B = \pi_B(C).
\end{equation*}
Assume the assertion holds for calls at greater depth.

We first record two properties of the proof weights. Bettors with rule
$R(C)$ have threshold $t$, and their proof weights form the probability
distribution obtained by sampling four correct bets independently from
$p$. Every other bettor with positive proof weight has a rule $(j, b_u)$
with $j \ge k$, and therefore does not bet in $C$. Consequently,
\begin{equation}
\label{eqn:fail-weight-mass}
Z := \sum_B \pi_B = 1 + \sum_{j=k}^{D-1} 2^{k-j} < 3.
\end{equation}

Consider one round of $C$, with child $C'$. Let $g_B$ be the payoff of bettor
$B$ in this round, and let $w_B$ and $w_B^+$ be its wealth before and after
the round. The wealth update gives
\begin{equation*}
\frac{w_B^+}{w_B}
= (1-c)\left(1 + \frac{g_B}{16}\right) + c\,m_B(C').
\end{equation*}
Writing
\begin{equation*}
A_B = (1-c)\left(1 + \frac{g_B}{16}\right) < 2,
\end{equation*}
we obtain
\begin{equation*}
A_B + c\,m_B(C')
\ge A_B\left(1 + \frac c2 m_B(C')\right).
\end{equation*}
Taking logarithms, multiplying by $\pi_B$, and summing gives
\begin{equation}
\label{eqn:fail-round}
\begin{aligned}
\sum_B \pi_B \ln\frac{w_B^+}{w_B}
&\ge Z\ln(1-c)
+ \sum_B \pi_B\ln\left(1 + \frac{g_B}{16}\right)
+ \sum_B \pi_B L_B(C') \\
&\ge 3\ln(1-c)
+ \mathbb{E}_q\left[\ln\left(1 + \frac{g_B}{16}\right)\right]
+ \sum_B \pi_B L_B(C').
\end{aligned}
\end{equation}
Here $\mathbb{E}_q$ means that we sample four correct bets independently
from $p$ and give the resulting bettor rule $R(C)$. The other bettors with
positive proof weight have payoff zero.

We next show that whenever $C'$ fails,
\begin{equation}
\label{eqn:fail-child-contribution}
\sum_B \pi_B L_B(C') \ge \frac{\alpha r}{K} \ge \frac18.
\end{equation}

The boosting rule always satisfies
\begin{equation*}
p'(u) \le \frac52 p(u),
\end{equation*}
where $p' = p(C')$. Hence the probabilities of four-bet sequences satisfy
\begin{equation}
\label{eqn:fail-four-bets}
q_B(C') \le \left(\frac52\right)^4 q_B(C).
\end{equation}

If the round is light, then $R(C') = R(C)$. For bettors with this rule,
\eqref{eqn:fail-four-bets} compares the child's proof weight with the
parent's. For a bettor with a future rule $(j, b_u)$, where $j \ge k+1$, we
have
\begin{align*}
\pi_B(C')
&= q_B(C')p'(u)2^{k+1-j} \\
&\le 2\left(\frac52\right)^5 q_B(C)p(u)2^{k-j} \\
&= 2\left(\frac52\right)^5 \pi_B(C).
\end{align*}
Since both $(5/2)^4$ and $2(5/2)^5$ are less than $K$, this proves
\begin{equation*}
\pi_B(C') \le K\pi_B(C)
\end{equation*}
for every bettor $B$. If $C'$ fails, it is an internal call by
Lemma~\ref{lem:base-case}, and therefore has $r$ rounds. Since every
$L_B(C')$ is nonnegative, the inductive hypothesis gives
\begin{equation}
\label{eqn:fail-light-child}
\sum_B \pi_B(C)L_B(C')
\ge \frac1K\sum_B \pi_B(C')L_B(C')
\ge \frac{\alpha r}{K}.
\end{equation}

Now suppose the round is heavy. Let $P$ be its set of eligible pivots:
\begin{equation*}
P = \left\{
u :
\sum_{w:s_w>s_u} p(w) < \frac15
\quad\text{and}\quad
\sum_{w:s_w\ge s_u} p(w) \ge \frac3{16}
\right\}.
\end{equation*}
Ordering the signed coordinates by decreasing score, and keeping tied
scores together, the score levels belonging to $P$ contain all the
probability mass between cumulative ranks $3/16$ and $1/5$. Thus
\begin{equation}
\label{eqn:fail-pivot-mass}
p(P) \ge \frac15 - \frac3{16} = \frac1{80}.
\end{equation}
Define a probability distribution on the eligible pivots by
\begin{equation*}
\rho(u) = \frac{p(u)}{p(P)} \quad (u \in P).
\end{equation*}
In particular,
\begin{equation}
\label{eqn:fail-pivot-probability}
\rho(u) \le 80p(u).
\end{equation}

Choose a pivot of largest score. If $C'$ fails with this choice, then its
returned point also fails for every other eligible pivot, since every other
pivot gives a target no larger than the chosen target.

For each $u \in P$, let $\pi_B^u(C')$ denote the child's proof weight if $u$
were selected as pivot. The child's distribution $p'$ is independent of
this choice. So are the algorithm's returned point and wealth multipliers:
pivots are used only in the proof.

The inductive hypothesis therefore gives, for every $u \in P$,
\begin{equation}
\label{eqn:fail-pivot-induction}
\sum_B \pi_B^u(C')L_B(C') \ge \alpha r.
\end{equation}

We compare the average of these proof weights with the parent's proof
weights. A bettor with rule $(k, b_u)$ receives the child's active proof
weight precisely when $u$ is chosen. Thus, using
\eqref{eqn:fail-four-bets} and~\eqref{eqn:fail-pivot-probability},
\begin{equation}
\label{eqn:fail-active-weight}
\begin{aligned}
\mathbb{E}_{v\sim\rho}\bigl[\pi_B^v(C')\bigr]
&= \rho(u)q_B(C') \\
&\le 80\left(\frac52\right)^4 p(u)q_B(C) \\
&= 3125\,\pi_B(C).
\end{aligned}
\end{equation}
For bettors with future rules $j \ge k+1$, the same comparison as in the
light case gives a factor of at most
\begin{equation*}
2\left(\frac52\right)^5 = \frac{3125}{16}.
\end{equation*}
All remaining bettors have zero child proof weight. Since both factors are
less than $K$, we have the pointwise bound
\begin{equation}
\label{eqn:fail-average-weight}
\mathbb{E}_{u\sim\rho}\bigl[\pi_B^u(C')\bigr]
\le K\pi_B(C).
\end{equation}
Averaging~\eqref{eqn:fail-pivot-induction} and applying
\eqref{eqn:fail-average-weight}, again using $L_B(C') \ge 0$, yields
\begin{equation*}
\alpha r
\le \sum_B \mathbb{E}_{u\sim\rho}\bigl[\pi_B^u(C')\bigr]L_B(C')
\le K\sum_B \pi_B(C)L_B(C').
\end{equation*}
This proves the first inequality in~\eqref{eqn:fail-child-contribution}
for heavy rounds as well. The second follows from
\begin{equation*}
\frac{\alpha r}{K}
= \frac{2^{19}+1}{2^{10}2^{12}}
\ge \frac18.
\end{equation*}

We can now bound the weighted log-return in every round. We use the
elementary inequality
\begin{equation}
\label{eqn:fail-log-inequality}
\ln\left(1 + \frac g{16}\right)
\ge \frac g{16} - \frac1{256},
\qquad g \in \{-1,0,1\}.
\end{equation}

\begin{itemize}
\item \textbf{If the round is light and the child succeeds,} every correct
bettor with threshold $t$ has nonnegative payoff. The expectation
in~\eqref{eqn:fail-round} is therefore nonnegative, as is the child
contribution. The round contributes at least
\begin{equation*}
3\ln(1-c).
\end{equation*}

\item \textbf{If the round is heavy and the child succeeds,} the four-bet
argument gives $\mathbb{E}_q[g_B] > 1/8$. By~\eqref{eqn:fail-log-inequality},
\begin{equation*}
\mathbb{E}_q\left[\ln\left(1 + \frac{g_B}{16}\right)\right]
\ge \frac1{256}.
\end{equation*}
Thus the round contributes at least
\begin{equation*}
3\ln(1-c) + \frac1{256}.
\end{equation*}

\item \textbf{If the child fails,} \eqref{eqn:fail-log-inequality} gives the
unconditional bound
\begin{equation*}
\mathbb{E}_q\left[\ln\left(1 + \frac{g_B}{16}\right)\right]
\ge -\frac{17}{256}.
\end{equation*}
By~\eqref{eqn:fail-child-contribution}, the child contribution is at least
$1/8 = 32/256$. Hence the round contributes at least
\begin{equation*}
3\ln(1-c) + \frac{15}{256}
\ge 3\ln(1-c) + \frac1{256}.
\end{equation*}
\end{itemize}

Suppose now that $C$ fails. By Lemma~\ref{lem:median}, at least half of its
rounds either have a failed child or are heavy rounds with a successful
child. Summing the preceding bounds over the $T$ rounds, and using the fact
that $\pi_B(C)$ is fixed throughout the call, gives
\begin{equation}
\label{eqn:fail-log-return}
\sum_B \pi_B(C)\ln m_B(C)
\ge T\left(3\ln(1-c) + \frac1{512}\right).
\end{equation}

Finally, for every bettor,
\begin{equation*}
L_B(C) = \ln\left(1 + \frac c2 m_B(C)\right)
\ge \ln m_B(C) - \ln\frac2c.
\end{equation*}
Combining this with~\eqref{eqn:fail-weight-mass}
and~\eqref{eqn:fail-log-return}, we obtain
\begin{equation}
\label{eqn:fail-final-contribution}
\sum_B \pi_B(C)L_B(C)
\ge T\left(3\ln(1-c) + \frac1{512}\right) - 3\ln\frac2c.
\end{equation}
Since $c = 2^{-14}$, we have
\begin{equation*}
\ln(1-c) \ge -2c,
\qquad
3\ln\frac2c = 45\ln2 < 45.
\end{equation*}
Also $T \ge r > 2^{19}$, including for the main call because $r_0 \ge r$.
Therefore~\eqref{eqn:fail-final-contribution} implies
\begin{align*}
\sum_B \pi_B(C)L_B(C)
&\ge T\left(\frac1{512} - \frac6{2^{14}} - \frac{45}{2^{19}}\right) \\
&= \frac{787}{2^{19}}\,T \\
&\ge \frac1{2^{10}}\,T = \alpha T.
\end{align*}
This completes the induction and proves the lemma.
\end{proof}

\section{Proof of Lemma~\ref{lem:potential-oracle}}
\label{app:potential-oracle}

The key is that each class of bettors is described by \emph{at most five
integer parameters}. Once we split a class according to which bet attains
the maximum at $u$, its contribution to $\Phi(u)$ is a sum of an affine
function over those parameters. The same split also gives a subgradient.

\begin{proof}
We use the succinct representation of the bettors described immediately
before the lemma. Each class fixes the signed coordinates of the four bets,
the type of threshold rule, and, when applicable, the signed coordinate of
the threshold bet. All bettors in a class have the same current wealth.

We first establish the counting fact needed to process a class efficiently.

Suppose that $m$ is a fixed constant, and that a bounded region
$Q \subseteq \mathbb{R}^m$ is specified by inequalities of the form
\begin{equation*}
z_i - z_j \le b_{ij},
\qquad i,j \in \{0,1,\dots,m\},
\end{equation*}
where $z_0 = 0$ and the $b_{ij}$ are integers. Given a polynomial
$P(z_1,\dots,z_m)$ of fixed degree with rational coefficients, we can compute
\begin{equation}
\label{eqn:oracle-polynomial-sum}
\sum_{z \in Q \cap \mathbb{Z}^m} P(z)
\end{equation}
in polynomial time in the binary encoding length of the inequalities and
coefficients.

To see this, eliminate the variables one at a time. After keeping only the
tightest bound for each ordered pair of indices, the inequalities involving
$z_m$ specify an interval
\begin{equation*}
L(z_1,\dots,z_{m-1}) \le z_m \le H(z_1,\dots,z_{m-1}),
\end{equation*}
where $L$ is the maximum of at most $m$ expressions of the form
$z_i + \ell_i$, and $H$ is the minimum of at most $m$ expressions of the form
$z_j + h_j$. Constant bounds are included by taking $i = 0$ or $j = 0$.

Partition the remaining integer points according to which expression
attains each of these two bounds, breaking ties by a fixed ordering. Each
resulting region is again defined by inequalities on differences of two
variables. Indeed, comparing two candidate bounds gives an inequality of
the form
\begin{equation*}
z_i - z_j \le b.
\end{equation*}
Strict comparisons can be replaced by non-strict comparisons with the
integer bound decreased by one. We also impose $L \le H$, which has the
same form.

On each resulting region, $L$ and $H$ are fixed affine expressions. The sum
\begin{equation*}
\sum_{z_m=L}^{H} P(z_1,\dots,z_m)
\end{equation*}
is then a polynomial in the remaining variables, of degree at most one
greater than that of $P$. For example, we can compute a polynomial $A$
satisfying
\begin{equation*}
A(z_1,\dots,z_{m-1},s+1) - A(z_1,\dots,z_{m-1},s)
= P(z_1,\dots,z_{m-1},s),
\end{equation*}
and evaluate the sum as
\begin{equation*}
A(z_1,\dots,z_{m-1},H+1) - A(z_1,\dots,z_{m-1},L).
\end{equation*}
Such a polynomial $A$ can be found by solving the triangular equations for
its coefficients.

We now repeat the procedure in one fewer variable. Since the original
dimension and degree are fixed, the number of resulting regions, the
degrees, and the number of coefficients are all bounded by constants. All
operations are exact rational arithmetic on numbers of polynomial encoding
length. This proves the counting fact.

We now apply it to the bettors.

Fix one class $\mathcal{C}$, and let $w_{\mathcal{C}}$ be the common wealth
of its bettors. Write its four bets as
\begin{equation*}
(i_1,a_1,\sigma_1),\dots,(i_4,a_4,\sigma_4),
\end{equation*}
where we interpret each $\sigma_j$ as $+1$ or $-1$. If the class has a
non-default threshold rule, write its threshold bet as
\begin{equation*}
(i_5,a_5,\sigma_5).
\end{equation*}
There are therefore $m = 4$ or $m = 5$ value parameters.

Because each $a_j$ is even, introduce integer variables
\begin{equation*}
z_j = \frac{\sigma_j a_j}{2}.
\end{equation*}
Writing $N = \lfloor n/2 \rfloor$, these satisfy
\begin{equation}
\label{eqn:oracle-parameter-bounds}
z_j \in \begin{cases}
[1,N] \cap \mathbb{Z}, & \sigma_j = +1, \\
[-N,-1] \cap \mathbb{Z}, & \sigma_j = -1.
\end{cases}
\end{equation}

The regions defining $\mathcal{C}$ constrain the quantities
\begin{equation*}
\sigma_j a_j = 2z_j
\quad\text{and}\quad
\sigma_j a_j - \sigma_\ell a_\ell = 2(z_j-z_\ell).
\end{equation*}
Consequently, after dividing the bounds by two and rounding appropriately,
the bettors in $\mathcal{C}$ correspond exactly to the integer points of a
bounded region defined by inequalities
\begin{equation}
\label{eqn:oracle-difference-constraints}
z_i - z_j \le b_{ij},
\end{equation}
including coordinate bounds by using $z_0 = 0$. Thus the counting fact
applies.

We next refine this region so that the threshold is an affine function of
$z$.

For default-rule bettors, the threshold is already the constant $1$. For a
non-default rule that has not yet become active in the current call, the
threshold is $n$. Such bettors contribute zero throughout $[1,n]^d$, since
every bet has score at most $n-1$, so we can ignore them.

For an active non-default rule, let $\zeta$ be the ancestor's proposed point
that determined its threshold. Then
\begin{equation*}
\tau_B = \max\bigl(1,\,2z_5 - \sigma_5\zeta_{i_5}\bigr).
\end{equation*}
Split the class into the two regions
\begin{equation*}
2z_5 - \sigma_5\zeta_{i_5} \le 1
\quad\text{and}\quad
2z_5 - \sigma_5\zeta_{i_5} > 1.
\end{equation*}
These are again constraints of the form~\eqref{eqn:oracle-difference-constraints},
after integer rounding. On each region, the threshold is a fixed affine
function $\theta(z)$: either
\begin{equation*}
\theta(z) = 1
\quad\text{or}\quad
\theta(z) = 2z_5 - \sigma_5\zeta_{i_5}.
\end{equation*}

Fix one such region. For a bettor represented by $z$, define
\begin{equation*}
F_0(z,x) = 0,
\qquad
F_j(z,x) = 2z_j - \sigma_j x_{i_j} - \theta(z),
\quad j \in \{1,2,3,4\}.
\end{equation*}
The bettor's potential contribution is
\begin{equation}
\label{eqn:oracle-affine-maximum}
U_B(x) = \max_{0 \le j \le 4} F_j(z,x).
\end{equation}

At the given point $u$, partition the region according to the \emph{least
index} $j \in \{0,1,2,3,4\}$ attaining this maximum. The region
corresponding to $j$ is specified by
\begin{equation}
\label{eqn:oracle-maximizer-regions}
F_j(z,u) > F_\ell(z,u) \quad (\ell < j),
\qquad
F_j(z,u) \ge F_\ell(z,u) \quad (\ell > j).
\end{equation}
These comparisons are again inequalities on individual variables or
differences of two variables. Their bounds are rational because $u$ is
rational, but they can be rounded to integer bounds without changing their
integer solutions.

Thus each original class has been divided into at most ten regions, each
still of the form required by the counting fact. The tie-breaking rule
ensures that every bettor belongs to exactly one region.

Fix one resulting region $R$, with selected index $j$. On this region,
\begin{equation*}
U_B(u) = F_j(z,u),
\end{equation*}
which is affine in the integer parameters $z$. We can therefore compute
exactly
\begin{equation}
\label{eqn:oracle-region-sums}
N_R = \#(R \cap \mathbb{Z}^m),
\qquad
H_R = \sum_{z \in R \cap \mathbb{Z}^m} F_j(z,u),
\end{equation}
using the counting fact with the polynomials $1$ and $F_j(z,u)$,
respectively.

The contribution of this region to $\Phi(u)$ is
\begin{equation}
\label{eqn:oracle-region-contribution}
w_{\mathcal{C}}H_R.
\end{equation}

To obtain the subgradient, define
\begin{equation}
\label{eqn:oracle-region-gradient}
v_R = \begin{cases}
0, & j = 0, \\
-\sigma_j e_{i_j}, & j \in \{1,2,3,4\},
\end{cases}
\end{equation}
where $e_i$ is the $i$-th standard basis vector. Since the threshold is fixed
for each bettor and does not depend on $x$, this is the gradient of the
selected affine function $F_j(z,x)$ with respect to $x$.

For every bettor represented by a point $z \in R \cap \mathbb{Z}^m$,
equation~\eqref{eqn:oracle-affine-maximum} gives
\begin{equation}
\label{eqn:oracle-supporting-inequality}
\begin{aligned}
U_B(x)
&\ge F_j(z,x) \\
&= F_j(z,u) + v_R \cdot (x-u) \\
&= U_B(u) + v_R \cdot (x-u)
\end{aligned}
\end{equation}
for every $x \in [1,n]^d$. This remains valid when several terms tie at
$u$: any affine term attaining the maximum gives such a supporting
inequality.

Define
\begin{equation}
\label{eqn:oracle-output}
\boxed{
\Phi(u) = \sum_R w_{\mathcal{C}(R)}H_R,
\qquad
g = \sum_R w_{\mathcal{C}(R)}N_Rv_R,
}
\end{equation}
where $\mathcal{C}(R)$ denotes the original wealth class containing $R$.
Multiplying~\eqref{eqn:oracle-supporting-inequality} by each bettor's
positive wealth and summing over all bettors yields
\begin{equation*}
\Phi(x) \ge \Phi(u) + g \cdot (x-u),
\end{equation*}
as required.

It remains to check the running time. After $T$ proposals, the
representation has at most
\begin{equation*}
(D+1)(2d)^5(2T+1)^{15}
\end{equation*}
classes. Each class produces at most ten regions. Each region requires two
polynomial sums in at most five integer variables, starting with
polynomials of degree at most one, so the counting procedure runs in
polynomial time in the binary encoding length of its data.

The bounds defining these regions have encoding length polynomial in
$\log n$ and the encoding length of $u$. The stored wealth values also have
polynomial encoding length: they start at $1$, and their updates use
additions and multiplication by fixed dyadic rational constants. Finally,
summing the resulting rational values and vectors takes polynomial time.

Thus both $\Phi(u)$ and the required rational vector $g$ can be computed in
polynomial time, without making any additional queries to $f$.
\end{proof}

\section{Proof of Lemma~\ref{lem:lp}}
\label{app:lp}

The stated bound follows from the counting procedure in
Lemma~\ref{lem:potential-oracle} and the rounded ellipsoid method. There is
also an integer-rounding step to justify: the ellipsoid method produces a
rational point, whereas Lemma~\ref{lem:balanced} requires a point in $G$.
The evenness of the bet values gives a rounding procedure that does not
increase the potential.

The running-time analysis keeps the cost of processing the wealth classes
separate from the cost of updating the ellipsoid.

\begin{proof}
Write
\begin{equation*}
\nu = d+1,
\qquad b = \lceil\log_2(n+1)\rceil,
\qquad L = 1+T+db.
\end{equation*}
Let $M$ denote the number of classes in the current succinct representation
of the bettors. Since $D = O(\log(d+1))$, the representation described in
the note satisfies
\begin{equation}
\label{eqn:lp-class-count}
M \le (D+1)(2d)^5(2T+1)^{15}
= O\!\left(\nu^6(T+1)^{15}\right).
\end{equation}

We first control the encoding lengths of the current wealth values. All
wealth values start at $1$, and the algorithm updates them using additions
and multiplication by fixed dyadic rational constants. After $T$ proposals,
including the splitting of wealth along the current recursion stack, there
is a common denominator $2^E$, with
\begin{equation*}
E = O(T+D) = O(L),
\end{equation*}
such that
\begin{equation*}
A_B := 2^E w_B
\end{equation*}
is a positive integer for every bettor $B$. We can find such an $E$ by
inspecting the wealth values stored in the $M$ classes.

Define the scaled potential
\begin{equation}
\label{eqn:lp-scaled-potential}
F(x) = 2^E\Phi(x) = \sum_B A_B U_B(x).
\end{equation}
Every threshold is an integer, so
\begin{equation}
\label{eqn:lp-integer-values}
F(x) \in \mathbb{Z}
\qquad\text{for every }x\in G.
\end{equation}

The total wealth in the current call is at most the initial total wealth
$|\mathcal{B}|$. Consequently,
\begin{equation*}
\sum_B A_B \le W,
\qquad W := 2^E|\mathcal{B}|.
\end{equation*}
The formula for $|\mathcal{B}|$ implies
\begin{equation}
\label{eqn:lp-wealth-size}
\log_2 W = O(L).
\end{equation}
Each $U_B$ is $1$-Lipschitz in the $L_\infty$-norm, because it is the maximum
of affine functions whose gradients are zero or signed coordinate vectors.
Hence
\begin{equation}
\label{eqn:lp-lipschitz}
|F(x)-F(y)| \le W\|x-y\|_\infty.
\end{equation}
Also, throughout $[1,n]^d$,
\begin{equation}
\label{eqn:lp-value-bound}
0 \le F(x) \le nW.
\end{equation}

We next make the running time of the oracle from
Lemma~\ref{lem:potential-oracle} explicit.

Suppose its query coordinates are dyadic rationals on a common precision
grid, and that each coordinate has encoding length at most $S$. This is
the form of the queries produced by the rounded ellipsoid implementation
used below.

For each wealth class, the proof of Lemma~\ref{lem:potential-oracle}
constructs at most ten regions in at most five integer variables. Its
counting procedure eliminates those variables and sums polynomials of
degree at most six. Thus the number of branches, coefficients, and
arithmetic operations per class is bounded by an absolute constant.

The comparisons defining a region require arithmetic on the query
coordinates and on integers of $O(L)$ bits. Once the comparisons have been
converted to integer bounds, the counting and summation operations also
involve numbers of $O(S+L)$ bits. Using elementary exact arithmetic, a
generous bound for processing one class is therefore
\begin{equation}
\label{eqn:lp-class-cost}
O\bigl((S+L)^3\bigr)
\end{equation}
bit operations.

It is useful to implement the oracle so that it returns the selected
supporting affine function
\begin{equation*}
a\cdot x+\beta
\end{equation*}
of $F$, satisfying
\begin{equation}
\label{eqn:lp-supporting-function}
F(x) \ge a\cdot x+\beta
\quad\text{for every }x,
\qquad F(u) = a\cdot u+\beta.
\end{equation}
Here $a\in\mathbb{Z}^d$ and $\beta\in\mathbb{Z}$. Indeed, for each bettor
the selected affine term has an integral constant term and gradient zero
or a signed coordinate vector, and its weight $A_B$ is integral.

The same region counts and first moments used in
Lemma~\ref{lem:potential-oracle} compute $a$ and $\beta$ directly. Moreover,
\begin{equation*}
|a_i| \le W,
\qquad |\beta| \le 2nW,
\end{equation*}
so these coefficients have $O(L)$ bits. The common dyadic denominator of
the query coordinates also keeps the evaluation of $a\cdot u+\beta$ within
$O(S+L)$ bits.

Consequently, the oracle, together with the vector arithmetic needed for a
separation query, can be implemented in
\begin{equation}
\label{eqn:lp-query-cost}
O\bigl((M+\nu^2)(S+L)^3\bigr)
\end{equation}
bit operations. This bound also covers one rounded ellipsoid update: the
update uses $O(\nu^2)$ arithmetic operations and a square-root
approximation, for which cubic bit complexity is more than sufficient.

We now explain how to find a rational point $u\in[1,n]^d$ satisfying
\begin{equation}
\label{eqn:lp-approximate-minimum}
F(u) \le \min_{x\in[1,n]^d}F(x)+\frac14.
\end{equation}

For a rational threshold $h$, consider
\begin{equation*}
K_h = \{x\in[1,n]^d:F(x)\le h\}.
\end{equation*}
We have an exact separation oracle for $K_h$. A point outside the box is
separated by a coordinate inequality. For a point $u$ inside the box,
compute the supporting affine function
in~\eqref{eqn:lp-supporting-function}. If $F(u)>h$, then
\begin{equation*}
a\cdot x+\beta \le h
\end{equation*}
is valid for every $x\in K_h$ and violated by $u$. If $a=0$, the same
inequality certifies that $K_h$ is empty.

Set
\begin{equation*}
\delta = \frac1{16},
\qquad \rho = \frac{\delta}{4W}.
\end{equation*}
Let
\begin{equation*}
F^* = \min_{x\in[1,n]^d}F(x).
\end{equation*}
We claim that
\begin{equation}
\label{eqn:lp-inscribed-ball}
h \ge F^*+\delta
\quad\Longrightarrow\quad
K_h\text{ contains a Euclidean ball of radius }\rho.
\end{equation}

To prove this, let $x^*$ minimize $F$, and let
\begin{equation*}
z = \left(\frac{n+1}{2},\dots,\frac{n+1}{2}\right).
\end{equation*}
The promise that the hidden vector has even coordinates implies $n\ge2$.
Define
\begin{equation*}
\lambda = \frac{\delta}{2W(n-1)},
\qquad y = (1-\lambda)x^*+\lambda z.
\end{equation*}
Then
\begin{equation*}
\|y-x^*\|_\infty \le \frac{\delta}{4W} = \rho,
\end{equation*}
and every coordinate of $y$ is at least $\rho$ from the boundary of the
box. Thus the Euclidean ball $B_2(y,\rho)$ lies in $[1,n]^d$. For every
$x$ in this ball, \eqref{eqn:lp-lipschitz} gives
\begin{equation*}
F(x)
\le F^*+W\|y-x^*\|_\infty+W\|x-y\|_\infty
\le F^*+\frac{\delta}{2}
\le h.
\end{equation*}
This proves~\eqref{eqn:lp-inscribed-ball}.

We use the rounded central-cut ellipsoid method of Gr{\"o}tschel,
Lov{\'a}sz, and Schrijver~\cite[Section~3.2]{GLS1993}. Its iteration and
precision parameters are given explicitly in (3.2.2)--(3.2.8): with outer
radius $R$ and final volume tolerance $\varepsilon_{\mathrm{vol}}$, it uses
\begin{equation*}
O\!\left(
d\log\frac1{\varepsilon_{\mathrm{vol}}}
+d^2\log(2R)
\right)
\end{equation*}
iterations, with a number of precision bits proportional to this bound.
The bounds on the magnitudes of the centers and ellipsoid matrices give
the same order of total bits per stored scalar. With an exact separation
oracle, any accepted point is actually feasible.

Take
\begin{equation*}
R = \nu n,
\qquad
\varepsilon_{\mathrm{vol}}
= \frac12\left(\frac{\rho}{\nu}\right)^d.
\end{equation*}
The initial ball contains the box. A Euclidean ball of radius $\rho$ has
volume greater than $\varepsilon_{\mathrm{vol}}$. Therefore, after the
prescribed number of iterations, the method either finds a point in $K_h$
or certifies that $K_h$ contains no such ball.
By~\eqref{eqn:lp-inscribed-ball}, the latter outcome implies
\begin{equation}
\label{eqn:lp-infeasibility-bound}
h < F^*+\delta.
\end{equation}

Equation~\eqref{eqn:lp-wealth-size} and the definitions of $R$, $\rho$, and
$\varepsilon_{\mathrm{vol}}$ give
\begin{equation*}
\log R = O(L),
\qquad
\log\frac1{\varepsilon_{\mathrm{vol}}} = O(dL).
\end{equation*}
Thus each such feasibility test uses
\begin{equation}
\label{eqn:lp-test-calls}
O(\nu^2L)
\end{equation}
separation calls, with
\begin{equation}
\label{eqn:lp-precision}
S = O(\nu^2L)
\end{equation}
bits per coordinate and per stored scalar. For $d=1$, interval bisection
gives the same bounds.

We perform a binary search using these tests. Initially, take
\begin{equation*}
\ell = 0, \qquad H = nW,
\end{equation*}
and store any point in the box as a point whose objective value is at most
$H$. We maintain
\begin{equation*}
\ell \le F^* \le H
\end{equation*}
and a stored point of value at most $H$.

At each step, test $h=(\ell+H)/2$.
\begin{itemize}
\item If the test returns $u\in K_h$, replace $H$ by $h$ and store $u$.
\item Otherwise, replace $\ell$ by $h-\delta$, which is a valid lower
bound by~\eqref{eqn:lp-infeasibility-bound}.
\end{itemize}
While $H-\ell>1/4=4\delta$, either update reduces the interval length by
at least a factor of $3/4$. Since $\log(nW)=O(L)$, after $O(L)$ tests we
have $H-\ell\le1/4$. The stored point then
satisfies~\eqref{eqn:lp-approximate-minimum}.

The total number of separation calls is therefore
\begin{equation}
\label{eqn:lp-total-calls}
O(\nu^2L^2),
\end{equation}
and all query thresholds have $O(L)$ bits.

It remains to turn the rational point $u$ into an integer minimizer.

For each coordinate $i$, choose two adjacent integers $e_i,o_i\in[1,n]$,
with $e_i$ even and $o_i$ odd, whose interval contains $u_i$. Write
\begin{equation*}
u_i = e_i+\epsilon_i t_i,
\qquad
\epsilon_i = o_i-e_i\in\{-1,+1\},
\qquad 0\le t_i\le1.
\end{equation*}
Choose a permutation $\pi$ such that
\begin{equation*}
t_{\pi(1)} \le t_{\pi(2)} \le \cdots \le t_{\pi(d)}.
\end{equation*}
Consider the simplex
\begin{equation}
\label{eqn:lp-rounding-simplex}
\Delta = \left\{
x:
x_i=e_i+\epsilon_i z_i,\quad
0\le z_{\pi(1)}\le\cdots\le z_{\pi(d)}\le1
\right\}.
\end{equation}
It contains $u$, and its $d+1$ vertices are grid points: in the ordered
$z$-coordinates, each vertex consists of an initial block of zeroes
followed by a block of ones.

We claim that every $U_B$, and hence $F$, is affine on $\Delta$.

For a bet $b=(i,a,\sigma)$, its score on this simplex is
\begin{equation}
\label{eqn:lp-simplex-score}
s_b(x) = \sigma(a-e_i)-\sigma\epsilon_i z_i.
\end{equation}
The constant $\sigma(a-e_i)$ is even. Thus every score has the form
\begin{equation*}
2k+z_i
\quad\text{or}\quad
2k-z_i
\end{equation*}
for some integer $k$.

The ordering of these score functions is fixed throughout $\Delta$. If
their even constant terms differ, the larger constant term determines
their weak ordering because $0\le z_i\le1$. If the constant terms agree,
their ordering is determined by the fixed ordering of the $z_i$, or by the
fact that every $z_i$ is nonnegative. Their ordering relative to the
integer constant $\tau_B$ is also fixed: a function $2k\pm z_i$ cannot
cross an integer constant in the interior of $0\le z_i\le1$.

It follows that
\begin{equation*}
U_B(x) = \max\bigl(\tau_B,\max_{b\in B}s_b(x)\bigr)-\tau_B
\end{equation*}
agrees with one affine function throughout $\Delta$, proving the claim.

Let $v^0,\dots,v^d$ be the vertices of $\Delta$. Since $u$ is a convex
combination of these vertices and $F$ is affine on $\Delta$,
\begin{equation}
\label{eqn:lp-rounding-bound}
\min_{0\le j\le d}F(v^j) \le F(u).
\end{equation}
We evaluate $F$ at these $d+1$ grid points using
Lemma~\ref{lem:potential-oracle}, and choose a vertex $x$ of minimum value.

Let
\begin{equation*}
F_G^* = \min_{z\in G}F(z).
\end{equation*}
By~\eqref{eqn:lp-approximate-minimum} and~\eqref{eqn:lp-rounding-bound},
\begin{equation*}
F(x) \le F(u) \le F^*+\frac14 \le F_G^*+\frac14.
\end{equation*}
Both $F(x)$ and $F_G^*$ are integers by~\eqref{eqn:lp-integer-values}.
Since $F(x)\ge F_G^*$, we conclude that
\begin{equation*}
F(x) = F_G^*.
\end{equation*}
Thus $x$ minimizes $\Phi$ over $G$, and Lemma~\ref{lem:balanced} implies
that $x$ is balanced.

Finally, combine the running-time bounds. There are $O(\nu^2L^2)$
separation calls. By~\eqref{eqn:lp-query-cost} and~\eqref{eqn:lp-precision},
each call and its ellipsoid update cost at most
\begin{equation*}
O\!\left((M+\nu^2)(\nu^2L)^3\right)
= O\!\left((M\nu^6+\nu^8)L^3\right).
\end{equation*}
The total is therefore
\begin{equation*}
O(\nu^2L^2)\cdot O\!\left((M\nu^6+\nu^8)L^3\right)
= O\!\left((M\nu^8+\nu^{10})L^5\right).
\end{equation*}
Using~\eqref{eqn:lp-class-count}, this is
\begin{equation*}
O\!\left(\bigl(\nu^{14}(T+1)^{15}+\nu^{10}\bigr)L^5\right)
= O\!\left(\nu^{14}(T+1)^{15}L^5\right),
\end{equation*}
since $\nu\ge1$ and $T+1\ge1$. Substituting $\nu=d+1$ gives
\begin{equation*}
\boxed{O\!\left((d+1)^{14}(T+1)^{15}L^5\right).}
\end{equation*}
Constructing the simplex and evaluating its $d+1$ vertices are also
covered by this bound.

Every operation uses the stored representation of the bettors, their
current wealth values, and their thresholds. No step queries $f$.
\end{proof}

\end{document}